\documentclass[11pt,a4paper]{article}

\usepackage[T1]{fontenc}
\usepackage[utf8]{inputenc}
\usepackage{lmodern}
\usepackage[margin=1in]{geometry}
\usepackage{amsmath,amssymb,amsthm}
\usepackage{booktabs}
\usepackage{tabularx}
\usepackage{array}
\usepackage{graphicx}
\usepackage{xcolor}
\usepackage[hyphens,spaces]{url}
\usepackage{hyperref}
\usepackage{xr}

\usepackage{tikz}
\usetikzlibrary{shapes,arrows,positioning,backgrounds,fit,calc}
\usepackage{listings}
\usepackage{fancyvrb}

\definecolor{backcolour}{rgb}{0.96,0.96,0.96}
\definecolor{codegray}{rgb}{0.5,0.5,0.5}

\lstdefinelanguage{Rocq}{
  keywords={Inductive, Record, Definition, Fixpoint, Theorem, Lemma, Proof, Qed, match, with,
  end, if, then, else, fun, forall, exists, let, in, Type, Prop, Set, Module, Require, Import, Export,
  Extract, Constant, Inlined, Extraction, From, Language, Print, Assumptions},
  keywordstyle=\color{blue!70!black}\bfseries,
  sensitive=true,
  comment=[s]{(*}{*)},
  commentstyle=\color{green!45!black}\itshape,
  stringstyle=\color{red!65!black},
  morestring=[b]",
}
\newcommand{\bcode}[1]{\texttt{\small #1}}

\newcommand{\codecommit}{\texttt{147b956}}

\newcommand{\ablationOrders}{79{,}165}
\newcommand{\contempReps}{5}
\newcommand{\contempHost}{saunders-608-22.local}
\newcommand{\contempCore}{2}
\newcommand{\contempCommit}{08b73e6}

\newcommand{\contempDeltaHash}{ba3d13a98d008ded}
\newcommand{\taxTreeUnguarded}{0.88}

\newcommand{\taxExtraction}{1.08}
\newcommand{\taxTreeExtraction}{0.98}
\newcommand{\pairTreeLo}{0.96}
\newcommand{\pairTreeHi}{1.00}
\newcommand{\pairListLo}{1.07}
\newcommand{\pairListHi}{1.09}
\newcommand{\listTaxLoPct}{6}
\newcommand{\listTaxHiPct}{8}

\newcommand{\guardOverheadPct}{29}
\newcommand{\demoGuardOverheadPct}{31}
\newcommand{\treeFasterPct}{12}
\newcommand{\demoTaxTreeUnguarded}{1.15}

\newcommand{\demoTaxExtraction}{1.06}
\newcommand{\demoTaxTreeExtraction}{0.97}

\newcommand{\medTreeUnguarded}{4.72}

\newcommand{\medTreeHand}{4.81}
\newcommand{\wordsTreeExtracted}{251.5}
\newcommand{\wordsTreeHand}{247.6}
\newcommand{\wordsListExtracted}{288.6}
\newcommand{\wordsListHand}{285.6}

\newcommand{\ablationcoretable}{%
\begin{tabular}{l l l r r r r r c}
\toprule
\textbf{Row} & \textbf{Commit} & \textbf{Variant} & \textbf{Median} & \textbf{IQR} & \textbf{msg/s} & \textbf{words/msg} & \textbf{vs 5b} & \textbf{Parity} \\
\midrule
4a & \texttt{08b73e6} & Verified tree engine, unguarded & 4.720\,s & 0.062 & 1{,}182{,}740 & 251.5 & 0.88$\times$ & pass \\
4b & \texttt{08b73e6} & Verified tree engine, guarded & 6.072\,s & 0.068 & 919{,}333 & 269.4 & 1.13$\times$ & pass \\
4c & \texttt{08b73e6} & Verified list engine & 6.026\,s & 0.040 & 926{,}474 & 288.6 & 1.12$\times$ & ref. \\
\midrule
5a & \texttt{08b73e6} & Hand-written OCaml, $O(n)$ shift & 5.570\,s & 0.010 & 1{,}002{,}235 & 285.6 & 1.03$\times$ & pass \\
5b & \texttt{08b73e6} & Hand-written OCaml, positions on demand & 5.383\,s & 0.012 & 1{,}037{,}166 & 279.7 & 1.00$\times$ & pass \\
5c & \texttt{08b73e6} & Hand-written OCaml, size-augmented tree & 4.813\,s & 0.016 & 1{,}159{,}839 & 247.6 & 0.89$\times$ & pass \\
\bottomrule
\end{tabular}}

\newcommand{\extReps}{10}
\newcommand{\extRuns}{2}
\newcommand{\extHost}{saunders-608-22.local}
\newcommand{\extCore}{2}

\newcommand{\extLevels}{9{,}777}

\newcommand{\extCppMed}{0.81}
\newcommand{\extHbtShare}{0.72}
\newcommand{\extCppShare}{0.18}

\newcommand{\externaltable}{%
\begin{tabular}{l l c r r r r c}
\toprule
\textbf{Row} & \textbf{Engine} & \textbf{Positions} & \textbf{Median} & \textbf{IQR} & \textbf{msg/s} & \textbf{vs 4a} & \textbf{Final book} \\
\midrule
4a & Verified tree engine, unguarded & yes & 4.593\,s & 0.062 & 1{,}215{,}496 & 1.00$\times$ & pass \\
4b & Verified tree engine, guarded & yes & 5.918\,s & 0.106 & 943{,}334 & 1.29$\times$ & pass \\
5c & Hand-written OCaml, size-augmented tree & yes & 4.707\,s & 0.065 & 1{,}185{,}994 & 1.02$\times$ & pass \\
\midrule
-- & hftbacktest (Rust, L3 FIFO queue model) & no & 3.321\,s & 0.065 & 1{,}681{,}015 & 0.72$\times$ & levels \\
-- & C++20 reference engine & no & 0.807\,s & 0.011 & 6{,}915{,}642 & 0.18$\times$ & levels \\
\bottomrule
\end{tabular}}

\hypersetup{
  colorlinks=true, linkcolor=blue!70!black, citecolor=blue!70!black, urlcolor=blue!70!black,
  pdftitle={The Verified Limit Order Book: Formal Proofs, Near-Zero Extraction Tax, and Asynchronous Shells for Market Simulation},
  pdfauthor={Alexander Litchev, Michael Okeke, Maksymilian Sieklinski, Nick Firoozye, Philip Treleaven}
}

\theoremstyle{definition}
\newtheorem{definition}{Definition}[section]
\newtheorem{theorem}{Theorem}[section]

\theoremstyle{remark}

\title{\textbf{The Verified Limit Order Book: Formal Proofs, Near-Zero Extraction Tax, and Asynchronous Shells for Market Simulation}}

\author{
  \textbf{Alexander Litchev} \quad \textbf{Michael Okeke} \quad \textbf{Maksymilian Sieklinski} \\[0.3em]
  \textbf{Nick Firoozye} \quad \textbf{Philip Treleaven} \\[0.5em]
  \small Department of Computer Science / Financial Computing \\
  \small University College London
}

\date{\today}

\begin{document}

\maketitle

\begin{abstract}
High-frequency and mid-frequency trading systems, and the backtesting platforms on which their strategies are evaluated, operate under stringent engineering constraints: they must process multi-million message streams while keeping their internal state exactly consistent, and a silent error in that state---a queue position that is not updated, a cached volume that drifts---corrupts every simulated fill computed from it. Interactive proof assistants (Rocq/Coq, Lean~4) can rule such errors out, but code extracted from them has traditionally carried a heavy runtime overhead: default extraction represents numbers as inductive data and inherits the asymptotics of the specification library, so that verified software is assumed to be far slower than hand-written code. We call this overhead the \emph{extraction tax}.

This paper presents the Verified Market Simulator (VMS), a research platform for measuring and minimising that tax on a concrete workload: reconstructing a limit order book, including the queue position of every resting order, from a historical order-by-order feed. Developed in Rocq and extracted to native OCaml~5, VMS features a two-tier refinement architecture in which an $O(\log n)$ (by design) size-augmented AVL-tree queue is proved to refine an $O(n)$ purely functional list specification along whole message traces, with identical queue-position deltas. A top-level theorem establishes that every message satisfying an explicit validity precondition preserves the book invariant (\bcode{ValidBook}): positions are running sums of resting sizes, cached volumes equal queued sizes, and order identifiers are unique within each price level. A formally verified runtime guard, usable with the verified engine or with a hand-written one, makes the engine robust to arbitrary input by rejecting invalid messages, and arrival-order time priority inside each price level is proved. All Rocq theorems are axiom-free (\texttt{coqchk}), though extraction directives necessarily introduce trusted mappings to OCaml native primitives. Measured on a cluster node against correct hand-written OCaml engines that produce bit-for-bit identical books, the extraction tax is not measurable for the tree engine (\taxTreeExtraction$\times$ the CPU time of a hand-written engine of the same design on a 5.58-million-message full-depth AAPL day) and \listTaxLoPct--\listTaxHiPct\% for the list engine; the runtime guard adds \guardOverheadPct\%. Because the size-augmented tree replaces linear queue scans with logarithmic operations, the tree engine runs in \taxTreeUnguarded$\times$ the CPU time of the best correct hand-written list engine on deep books; formal proof of refinement makes this algorithmic improvement safe to adopt without risk of semantic divergence.
\end{abstract}

\section{Introduction}
\label{sec:intro}

While pioneering systems such as seL4 and CompCert have demonstrated that microkernels and optimizing compilers can be verified with high operational performance, interactive proof assistants (Rocq/Coq, Lean~4, Isabelle/HOL) have often seen their extracted functional code face a substantial runtime ``extraction tax''. Rocq's default extraction to OCaml utilises Rocq's own native types and data structures, representing numbers as inductive data (naturals in unary, integers in binary), using maps with the specification library's own data structures, and inheriting whatever asymptotic behaviour those specification-oriented structures have~\cite{letouzey2008}: the standard library's list reversal, for instance, is defined by repeated append and takes quadratic time. These native types and structures are often considerably less efficient than hand-written code, and the resulting slowdown is commonly taken to rule out verified code where throughput matters.

The core research objective of this work is to investigate formal verification co-design methodologies that minimise this tax for limit order book (LOB) engines. Correct LOB state matters in two domains: (1) \textbf{live order placement and management}, where order routing and queue tracking must be free of software defects, and (2) \textbf{backtesting and strategy simulation}, where accurate matching and queue logic is essential for evaluating quantitative strategies before capital is deployed. This paper addresses the second: replaying an exchange's order-by-order (``Level~3'') feed to reconstruct the book, including the \emph{queue position} of every resting order, which is what a backtest of a passive strategy needs to decide when a simulated order would have been filled. That exact L3 reconstruction also supplies ground-truth queue-ahead and cancellation-ahead labels for a companion empirical study (\texttt{research/queue\_position/} and the public \texttt{vms-core} extension) that estimates resting queue position from Level~2 feeds alone.

Auditable replay requires an investigator to identify the input event and explain the resulting change in book state. VMS records provenance where supported by the ingestion pipeline (Section~\ref{sec:provenance}), and its Rocq refinement proofs establish that the tree implementation computes the same queue-position changes as the list specification (\bcode{tree\_run\_from\_empty\_refines}, \bcode{reduce\_liquidity\_delta\_sound}). Together these support investigating which recorded event moved an order forward and whether the reported change follows from the replay model, while leaving full per-order linkage back to raw messages as future work.

Limit order book simulation methodologies encompass both \emph{deterministic historical feed replay} (replaying recorded market data streams to evaluate passive fills and queue priority) and \emph{stochastic simulation} (generating synthetic order flow to evaluate strategy performance under dynamic market conditions)~\cite{jain2024}. Across both paradigms, the engine must guarantee exact state consistency, ensuring that order priority is preserved and passive fills are calculated without corrupting book invariants.

In algorithmic trading and quantitative backtesting, internal state fidelity is critical: simulated execution fills, queue wait times, and slippage models depend directly on the simulator's internal representation of order priority and depth. Traditional approaches to simulator reliability rely on unit testing, integration suites, and differential fuzzing. Testing and fuzzing catch many defects, but they only sample from a sparse subset of an astronomical state space. In stateful systems like limit order books, defects rarely manifest as immediate crashes; rather, they emerge as cumulative \emph{state drift} across multi-million message traces---such as unhandled corner cases in partial cancellations, volume under-reductions, or subtle priority misallocations. Some divergence from reality is unavoidable due to public feed constraints---unobserved hidden executions, depth truncation, and minimum-quantity rules (Section~\ref{sec:fidelity})---making it essential that the engine itself is above suspicion.

This vulnerability to corner cases becomes acute in two increasingly important settings: autonomous AI agents and open-source infrastructure. When training reinforcement learning agents in simulation, optimization algorithms are notorious for specification gaming: an agent will ruthlessly discover and exploit any latent loophole or accounting glitch in the simulator's transition rules (such as unpenalized priority retention or synthetic fill generation), learning strategies that yield exceptional simulated performance but collapse immediately on live venues~\cite{krakovna2020}. Adversarial human actors operate under an identical incentive: when financial infrastructure is open-sourced, adversaries can inspect the code directly or use automated fuzzers to locate unverified edge cases and weaponize them for financial exploit.

Formal verification removes one fundamental class of vulnerabilities: software implementation defects in the core state transition logic. By proving inductive structural invariants that hold across all execution traces satisfying the stated precondition, formal methods establish that the engine strictly adheres to queue conservation and priority laws. While feed preprocessors, concurrency shells, and fill models remain outside the verified kernel, formal verification eliminates core book corruption from the list of suspects when evaluating learning agent behaviors or auditing open-source financial software.

This paper presents the design, formalisation, extraction, and evaluation of the Verified Market Simulator (VMS). VMS adopts a ``Functional Core, Imperative Shell'' (FCIS) architecture: the core order book state transition is a purely functional kernel written and proved in Rocq and extracted to OCaml, while binary parsing, memory-mapped input, inter-process strategy bridges, and multicore domain communication reside in an unverified OCaml~5 shell~\cite{sivaramakrishnan2020}. This decomposition provides an effective engineering boundary for high-throughput deployment: the verified kernel operates as a pure state transition function, isolating mathematical reasoning from runtime side effects. Because VMS replays the exchange's post-match record of executions, it is a deterministic \emph{reconstruction} kernel rather than a matching engine; properties enforced upstream by the venue matching engine, such as the absence of crossed books, are feed-level invariants (Section~\ref{sec:scope}).

\subsection{Summary of Contributions}

The primary contribution of this work is a formally verified order book reconstruction kernel whose extracted code runs as fast as hand-written OCaml of the same design. Specifically:

\begin{enumerate}
    \item \textbf{Mechanised Core \& Refinement Proofs:} A two-tier queue refinement in Rocq proving that an $O(\log n)$ size-augmented AVL-tree queue refines an $O(n)$ functional list specification (\bcode{tree\_enqueue\_equiv}, \bcode{tree\_cancel\_equiv}), lifted to whole message traces with identical queue-position deltas (\bcode{tree\_run\_from\_empty\_refines}). The top-level theorem \bcode{process\_message\_valid} establishes that every message satisfying the precondition \bcode{ValidMessage} preserves \bcode{ValidBook}. A guarded total engine preserves the invariant on arbitrary input (\bcode{tree\_safe\_run\_valid}), and arrival order inside every price level is preserved (\bcode{tree\_process\_message\_time\_priority}). All theorems are closed under the global context.
    \item \textbf{Near-Zero-Tax Extraction:} Targeted extraction directives (\bcode{Extraction.v}) map Rocq integers, comparisons, maps and list operations onto OCaml's native ones, and the extracted function is the tree engine itself, with no operational substitution. Against correct hand-written OCaml engines that produce bit-for-bit identical books and deltas, the extracted tree engine takes \taxTreeExtraction$\times$ the CPU time of a hand-written engine of the same design and the extracted list engine \taxExtraction$\times$; a verified runtime guard adds \guardOverheadPct\%. We list the trust each directive adds.
    \item \textbf{Asynchronous Dual-Loop Deployment Shell:} The asynchronous dual-loop architecture and atomic parameter gateway are not standalone inventions but the direct deployment consequence of functional verifiability. The FCIS decomposition isolates the pure verified kernel and gives a clean separation of concerns: background strategy re-estimation runs in its own OCaml~5 domain and hands parameters to the tick loop through single-writer atomic cells. The shell is unverified.
    \item \textbf{Empirical Data Ingestion, Fidelity \& Provenance:} LOBSTER and CME order-by-order feeds are mapped onto engine events by a preprocessing pipeline, and an extracted decision procedure counts the messages that violate the precondition on real data. We separate discrepancies caused by the engine from those caused by incomplete public data, and document which parts of the data lineage are proved, which are enforced by types and which are recorded but trusted.
\end{enumerate}

All order book state transitions, queue refinement equivalences, and delta calculations reside outside the Trusted Computing Base (TCB) and are mechanically checked by Rocq. The boundaries of what is proved, what is trusted, and what is tested are specified in Section~\ref{sec:tcb} (Table~\ref{tab:tcb}).

\section{Literature Review \& Verification Methodologies}
\label{sec:related}

The design of VMS draws upon three bodies of research: the formalisation of financial markets, the translation of verified specifications into executable code, and the recent use of large language models to produce formal proofs at scale. The systems literature on lock-free concurrency, relaxed memory, hot-path engineering and control-theoretic separation, which informs the unverified shell, is reviewed in Supplementary Material Part~I (Appendix~C).

\subsection{Formal Verification of Financial Auctions and Invariant Enforcement}

The formalisation of financial auction mechanisms within interactive proof assistants originated with static call markets. Sarswat and Singh~\cite{sarswat2020} constructed mechanised proofs of double-sided auctions in Coq, establishing fairness, uniformity and individual-rationality properties. Natarajan, Sarswat and Singh~\cite{natarajan2021} extended this foundational work to double-sided auctions with multi-unit quantities.

As markets shifted toward continuous trading, research expanded to Continuous Double Auctions (CDAs). Garg and Sarswat~\cite{garg2024} give an efficient verified implementation of continuous double auctions that matches $n$ orders in $O(n\log n)$ time, prove a matching lower bound, and extract a verified OCaml program intended as an automated checker of exchange trade logs. Both their development and VMS identify linear list traversals as the primary performance bottleneck in verified functional auction models and transition to balanced tree structures to scale to multi-million order streams. However, while Garg and Sarswat formalise continuous double auction matching and lower bounds, VMS formalises deterministic order-by-order Level-3 feed reconstruction with exact per-order queue-position tracking and size-augmented AVL refinement. In parallel, \v{Z}uni\'{c}~\cite{zunic2023} gives a declarative model of a minimal sequential market and proves its basic properties.

Industrial applications of formal methods in finance have also advanced. Passmore and Ignatovich~\cite{passmore2017} used Imandra to model and verify the auction logic of Goldman Sachs' SIGMA~X Multilateral Trading Facility, detecting subtle edge cases before venue deployment. VMS differs from all of these in two respects: it reconstructs a book from a feed rather than matching orders, and its primary object of study is the runtime cost of extracted code and how to minimise it.

\subsection{Memory Management and Functional In-Place Mutation}

Latency-sensitive execution systems require predictable latency profiles, which tracing garbage collectors disturb through collection pauses. Minsky and Weeks~\cite{minsky2008} described Jane Street's industrial adoption of OCaml for quantitative trading, showing how algebraic data types, parametric polymorphism and immutability reduce operational defects, and that a garbage-collected functional language can be engineered for this domain.

In language design, Reinking, Xie, de Moura and Leijen~\cite{reinking2021} introduced the Perceus reference-counting scheme for the Lean~4 runtime. Perceus detects when an immutable heap reference is unique (reference count of one), enabling in-place mutation with reuse (``functional but in-place''): functional programs perform destructive updates of uniquely referenced data without allocating, while preserving purely functional semantics.

Rocq extraction to OCaml has no such mechanism. VMS's extracted kernel allocates on every update of its persistent maps and trees; the native-map directives of Section~\ref{sec:extraction} reduce the cost of each operation rather than eliminating allocation. Section~\ref{sec:alloc} reports the measured allocation per message.

\subsection{Classification of Co-Design and Translation Frameworks}

\begin{figure}[htbp]
\centering
\begin{tikzpicture}[node distance=0.5cm and 0.2cm, auto, >=stealth']
    \node [draw, rounded corners, fill=gray!12, text width=7.2cm, align=center, font=\scriptsize\bfseries] (top) {Verification Co-Design Methodologies};
    \node [draw, rounded corners, fill=blue!10, text width=3.5cm, below left=0.5cm and -0.8cm of top, align=center, font=\tiny\bfseries] (fwd) {FORWARD SYNTHESIS};
    \node [draw, rounded corners, fill=green!10, text width=3.5cm, below right=0.5cm and -0.8cm of top, align=center, font=\tiny\bfseries] (rev) {REVERSE TRANSLATION};
    \node [draw, fill=blue!5, text width=3.4cm, below=0.3cm of fwd, align=center, font=\tiny] (rocq) {\textbf{Rocq-to-OCaml Extraction}\\(VMS Verified Kernel)};
    \node [draw, fill=blue!5, text width=3.4cm, below=0.2cm of rocq, align=center, font=\tiny] (certi) {\textbf{CertiCoq-to-C}\\(verified compilation of Gallina)};
    \node [draw, fill=blue!5, text width=3.4cm, below=0.2cm of certi, align=center, font=\tiny] (cake) {\textbf{CakeML / Lean~4}\\(verified ML; Lean-to-C with Perceus)};
    \node [draw, fill=green!5, text width=3.4cm, below=0.3cm of rev, align=center, font=\tiny] (coqocaml) {\textbf{coq-of-ocaml}\\(Shallow OCaml Embedding)};
    \node [draw, fill=green!5, text width=3.4cm, below=0.2cm of coqocaml, align=center, font=\tiny] (aeneas) {\textbf{Aeneas / Creusot}\\(Rust to Lean / Why3)};
    \node [draw, fill=green!5, text width=3.4cm, below=0.2cm of aeneas, align=center, font=\tiny] (cameleer) {\textbf{Cameleer}\\(OCaml-to-Why3 / Gospel)};
    \draw[->, thick] (top) -| (fwd);
    \draw[->, thick] (top) -| (rev);
    \draw (fwd) -- (rocq); \draw (rocq) -- (certi); \draw (certi) -- (cake);
    \draw (rev) -- (coqocaml); \draw (coqocaml) -- (aeneas); \draw (aeneas) -- (cameleer);
\end{tikzpicture}
\caption{Classification of verification translation frameworks and co-design methodologies.}
\label{fig:taxonomy}
\end{figure}
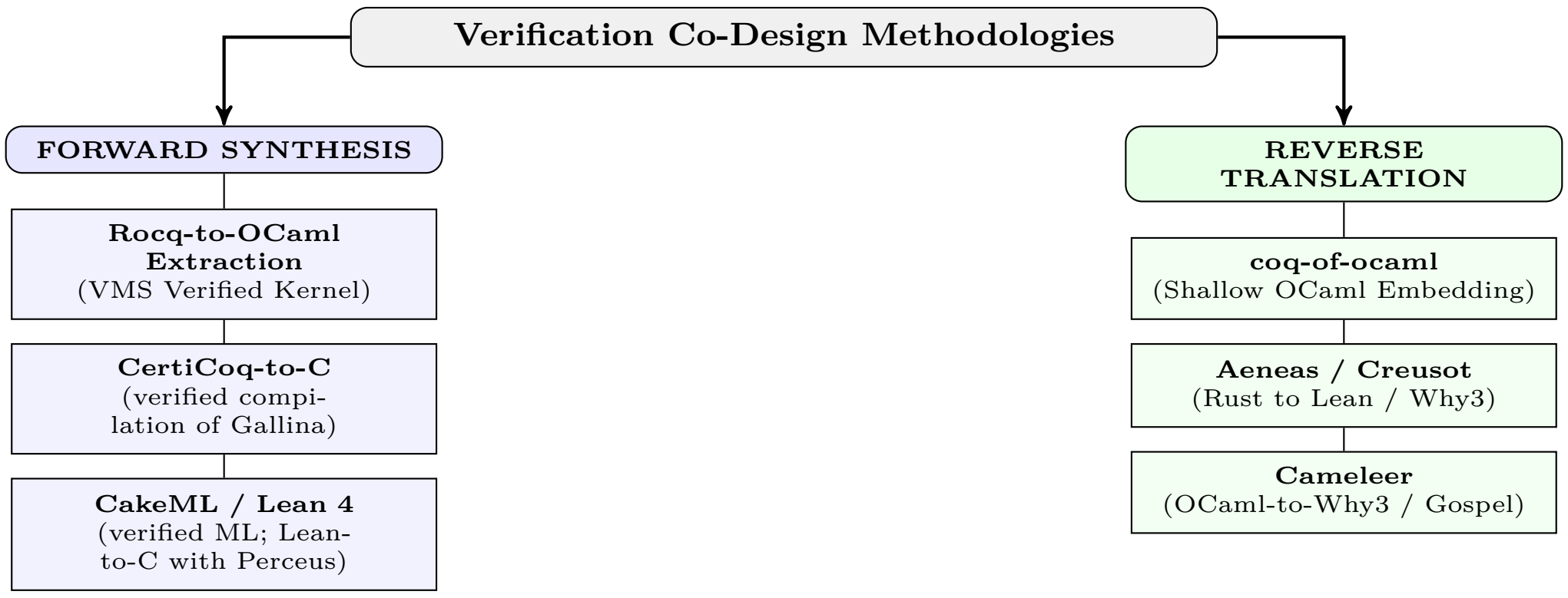

Formal software verification pipelines rely on distinct translation paradigms to bridge mathematical specifications and executable targets. Figure~\ref{fig:taxonomy} classifies forward synthesis against reverse translation and deductive verification.

\begin{enumerate}
    \item \textbf{Forward Synthesis via Rocq-to-OCaml Extraction (VMS Pipeline):} Algorithms and data structures are specified and verified inside Rocq. During compilation, Rocq's extraction mechanism strips proof terms and synthesises functional OCaml code; extraction is part of the trusted base~\cite{letouzey2008}, and MetaCoq verifies type checking and erasure for Coq in Coq~\cite{sozeau2020}. VMS optimises this pipeline by substituting Rocq's inductive integers, comparisons, maps and list functions with OCaml's native ones (Section~\ref{sec:extraction}).
    \item \textbf{Verified Compilation (CertiCoq, CakeML, Lean~4):} CertiCoq compiles Gallina---the functional specification and programming language of Rocq, in which the definitions that VMS extracts are written---to C through a verified pipeline~\cite{certicoq2017}, Forster, Sozeau and Tabareau~\cite{forster2024} formalise verified extraction from Coq to OCaml in MetaCoq, establishing correctness for type erasure and functional translation. However, their correctness guarantees do not extend to custom extraction directives (\texttt{Extract Inductive} or \texttt{Extract Inlined Constant}); such directives remain unverified axioms in the trusted computing base, motivating our explicit audit of extraction assumptions (Section~\ref{sec:extraction}). CakeML is an ML compiler verified end to end in HOL4~\cite{cakeml2014}. Lean~4 compiles to C with Perceus reference counting, so that uniquely referenced data can be updated in place~\cite{reinking2021,lean42021}.
    \item \textbf{Reverse Translation via \texttt{coq-of-ocaml}:} Developers write ordinary OCaml, which is translated into Rocq definitions for post-hoc verification. Native code speed is preserved, but proofs are made about machine-shaped terms, which increases proof-engineering effort.
    \item \textbf{Functional Purification and Deductive Verification for Rust (Aeneas, Creusot):} Aeneas translates safe Rust into pure functional models for a proof assistant~\cite{aeneas2022}; Creusot translates Rust programs into specifications verified with Why3 and SMT solvers~\cite{denis2022}.
    \item \textbf{Deductive Verification for OCaml (Cameleer):} Cameleer annotates OCaml functions with Gospel contracts and compiles them to WhyML for automated provers.
\end{enumerate}

Forward synthesis guarantees that the executable is the proved artefact but inherits the performance of the extracted representation; reverse translation keeps native performance but proves properties of code written for a machine rather than for a proof. VMS takes the forward route and shows how far targeted extraction directives go. Jane Street's experience with OCaml in trading~\cite{minsky2008} motivates OCaml as the target.

\subsection{LLM-Assisted Formal Verification}

Large language models are changing the cost of producing formal proofs. Lucas et al.~\cite{lucas2026} report Claude producing Rocq proofs that 239 fuzz-test entry points across 123 OSS-Fuzz libraries cannot crash on any input, reasoning about compiled RISC-V binaries, and finding bugs that had survived extensive fuzzing; they also stress that a checked proof is only as good as its specification and trusted semantics. VMS is far smaller and works at a different level---a functional specification, a refinement and extraction rather than machine code---but it was built the same way: the specification, the engines, the proofs and their differential test harnesses were written with LLM assistance (Google Gemini and Anthropic Claude), while the authors set the invariants and the precondition and decided what counted as proved. What makes the result trustworthy is that acceptance is mechanical: \texttt{coqchk} must report no axioms, every number is regenerated from a committed log, and every engine is checked for bit-for-bit parity with the verified one (Section~\ref{sec:discussion}).

\subsection{Limit Order Book Simulation}

LOBSTER reconstructs NASDAQ order books from ITCH data and distributes message and order-book files~\cite{huang2011}; Jain et al.\ survey LOB simulation methodologies~\cite{jain2024}. Open-source backtesters such as hftbacktest~\cite{hftbacktest} reconstruct Level-3 books with FIFO queue models. In agent-based market simulation, Byrd, Hybinette and Balch~\cite{byrd2020} developed ABIDES, a discrete-event simulator for market microstructure, and Frey et al.~\cite{frey2023} introduced JAX-LOB, an open-source limit order book implementation tailored for GPU-accelerated reinforcement learning and batched execution. None of these engines provides formal machine-checked proofs of order book invariant preservation.

\section{System Architecture: The Decoupled Dual-Loop Paradigm}
\label{sec:system_architecture}

Algorithmic trading systems require two capabilities that are traditionally in conflict: fast, predictable tick processing and complex statistical strategy estimation. In conventional monolithic architectures, strategy estimation (matrix inversions, intensity fitting, model inference) is embedded directly in the tick-processing thread, so every slow calculation delays the next tick.

A central architectural trade-off is between synchronous inline parameter estimation and the asynchronous dual loop. A synchronous inline architecture eliminates inter-domain communication and atomic synchronization overheads, executing strategy adjustments directly on the tick thread. However, any latency spike in statistical re-estimation (e.g., matrix inversion or non-linear parameter fitting) blocks market data ingestion, inducing head-of-line queuing delays. The decoupled dual-loop architecture resolves this by isolating analytical calculation to an asynchronous domain. In multicore environments, thread scheduling across domains introduces non-deterministic sampling intervals: the fast loop samples the latest parameter snapshot available at tick arrival time, but the exact tick at which a parameter update takes effect can vary across repeated executions depending on operating system thread scheduling.

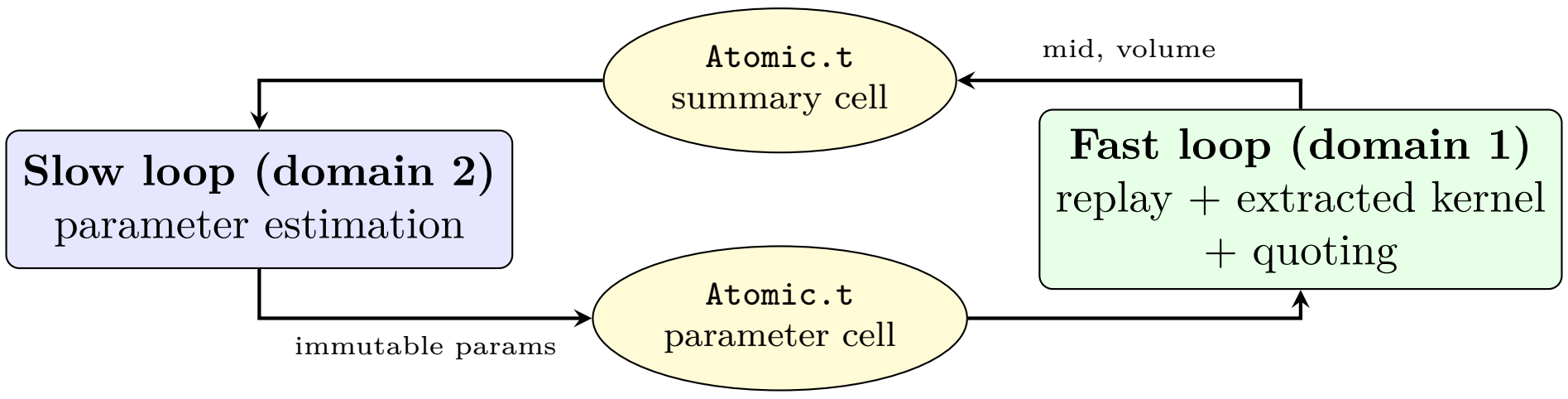
\begin{figure}[htbp]
\centering
\begin{tikzpicture}[node distance=1.2cm and 2.4cm, box/.style={draw, rounded corners=3pt, minimum width=3.4cm, minimum height=1.1cm, align=center, font=\small}, arr/.style={->, >=stealth, thick}]
  \node[box, fill=blue!10] (slow) {\textbf{Slow loop (domain 2)}\\parameter estimation};
  \node[box, fill=green!10, right=4.2cm of slow] (fast) {\textbf{Fast loop (domain 1)}\\replay + extracted kernel\\+ quoting};
  \node[draw, ellipse, fill=yellow!20, font=\scriptsize, align=center] (m1) at ($(slow)!0.5!(fast)+(0,0.95)$) {\texttt{Atomic.t}\\summary cell};
  \node[draw, ellipse, fill=yellow!20, font=\scriptsize, align=center] (m2) at ($(slow)!0.5!(fast)+(0,-0.95)$) {\texttt{Atomic.t}\\parameter cell};
  \draw[arr] (fast) |- (m1) node[pos=0.75, above, font=\tiny] {mid, volume};
  \draw[arr] (m1) -| (slow);
  \draw[arr] (slow) |- (m2) node[pos=0.75, below, font=\tiny] {immutable params};
  \draw[arr] (m2) -| (fast);
\end{tikzpicture}
\caption{Decoupled dual-loop shell (\texttt{decoupled\_multicore\_runner.ml}). The fast loop posts a summary (mid-price, accumulated volume) to one single-writer cell; the slow loop publishes immutable parameter records through the other. Only the kernel inside the fast loop is verified.}
\label{fig:dual}
  \label{fig:dual_loop_flow}
\end{figure}

VMS resolves this conflict with a \textbf{Decoupled Dual-Loop Architecture} structured into four decoupled execution containers (Figure~\ref{fig:decoupled_architecture}). Following the FCIS pattern, it divides runtime execution into two asynchronous loops running in separate OCaml~5 domains (Figure~\ref{fig:dual_loop_flow}):

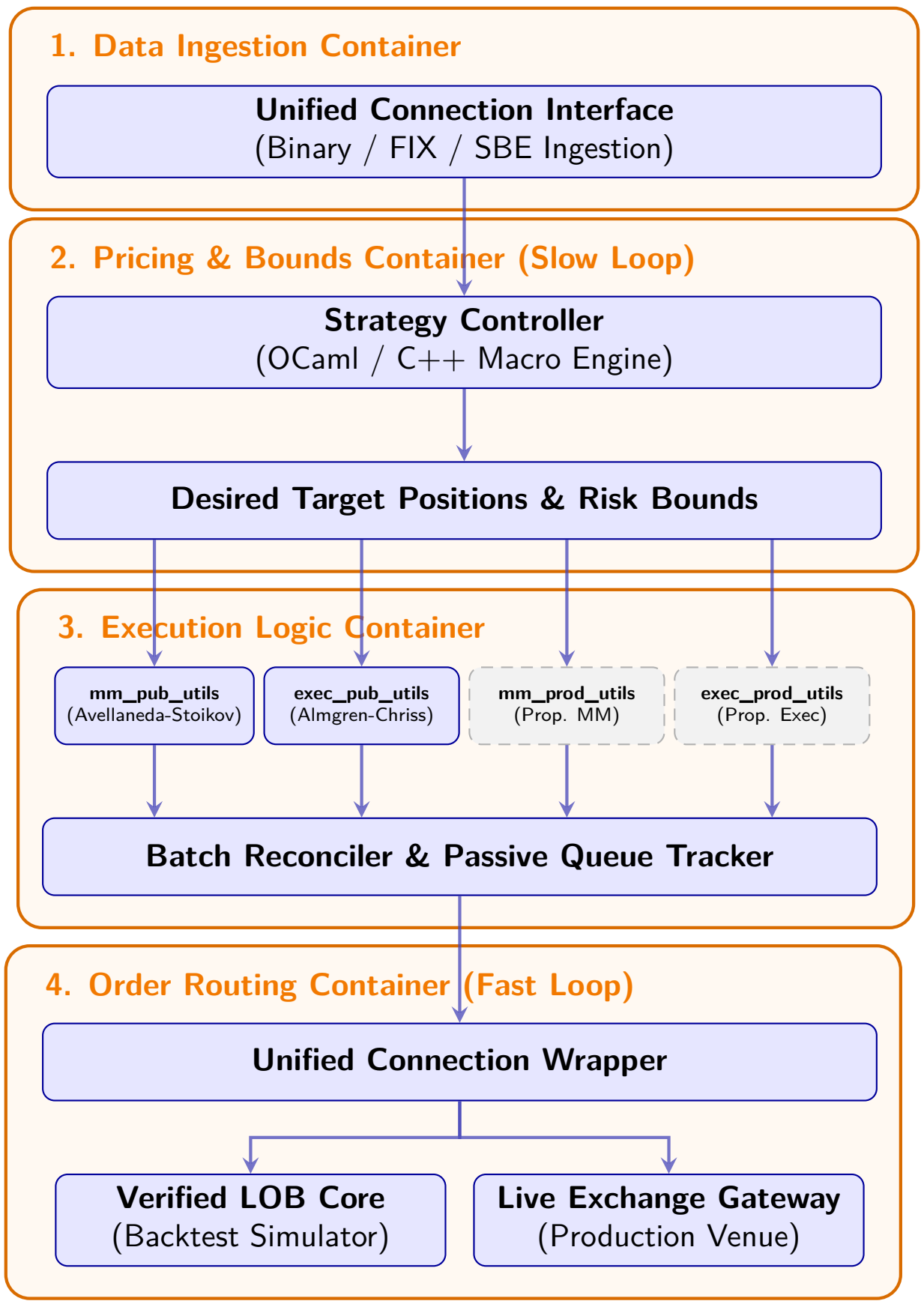
\begin{figure}[htbp]
\centering
\begin{tikzpicture}[scale=0.80, transform shape,
  widebox/.style={draw=blue!60!black, rectangle, fill=blue!10, rounded corners=3pt, font=\sffamily\small, minimum width=9.2cm, minimum height=0.85cm, align=center},
  halfbox/.style={draw=blue!60!black, rectangle, fill=blue!10, rounded corners=3pt, font=\sffamily\small, minimum width=4.3cm, minimum height=0.85cm, align=center},
  quarterbox/.style={draw=blue!60!black, rectangle, fill=blue!10, rounded corners=3pt, font=\sffamily\tiny, minimum width=2.15cm, minimum height=0.85cm, align=center},
  dashedquarterbox/.style={draw=gray!60, rectangle, densely dashed, fill=gray!10, rounded corners=3pt, font=\sffamily\tiny, minimum width=2.15cm, minimum height=0.85cm, align=center},
  groupbox/.style={draw=orange!85!black, fill=orange!5, rounded corners=6pt, thick},
  grouptitle/.style={font=\sffamily\small\bfseries, color=orange!95!black, anchor=north west},
  arrow/.style={->, >=stealth, thick, color=blue!45!gray, opacity=0.75}
]
  \node (uci) [widebox] {\textbf{Unified Connection Interface}\\ (Binary / FIX / SBE Ingestion)};
  \node (sc) [widebox, below=1.3cm of uci] {\textbf{Strategy Controller}\\ (OCaml / C++ Macro Engine)};
  \node (dtp) [widebox, below=0.8cm of sc] {\textbf{Desired Target Positions \& Risk Bounds}};
  \node (execpub) [quarterbox, below left=1.4cm and 0.05cm of dtp.south] {\textbf{exec\_pub\_utils}\\ (Almgren-Chriss)};
  \node (mmpub) [quarterbox, left=0.1cm of execpub] {\textbf{mm\_pub\_utils}\\ (Avellaneda-Stoikov)};
  \node (mmprod) [dashedquarterbox, right=0.1cm of execpub] {\textbf{mm\_prod\_utils}\\ (Prop. MM)};
  \node (execprod) [dashedquarterbox, right=0.1cm of mmprod] {\textbf{exec\_prod\_utils}\\ (Prop. Exec)};
  \node (reconciler) [widebox, below=0.8cm of execpub.south east] {\textbf{Batch Reconciler \& Passive Queue Tracker}};
  \node (ucw) [widebox, below=1.4cm of reconciler] {\textbf{Unified Connection Wrapper}};
  \node (lob) [halfbox, below left=0.8cm and 0.15cm of ucw.south] {\textbf{Verified LOB Core}\\ (Backtest Simulator)};
  \node (live) [halfbox, below right=0.8cm and 0.15cm of ucw.south] {\textbf{Live Exchange Gateway}\\ (Production Venue)};
  \begin{scope}[on background layer]
    \path ([xshift=-0.4cm, yshift=0.85cm]uci.north west) coordinate (c1nw) ([xshift=0.4cm, yshift=-0.35cm]uci.south east) coordinate (c1se);
    \draw[groupbox] (c1nw) rectangle (c1se);
    \node[grouptitle] at ([xshift=0.3cm, yshift=-0.15cm]c1nw) {1. Data Ingestion Container};
    \path ([xshift=-0.4cm, yshift=0.85cm]sc.north west) coordinate (c2nw) ([xshift=0.4cm, yshift=-0.35cm]dtp.south east) coordinate (c2se);
    \draw[groupbox] (c2nw) rectangle (c2se);
    \node[grouptitle] at ([xshift=0.3cm, yshift=-0.15cm]c2nw) {2. Pricing \& Bounds Container (Slow Loop)};
    \path ([xshift=-0.4cm, yshift=0.85cm]mmpub.north west) coordinate (c3nw) ([xshift=0.4cm, yshift=-0.35cm]reconciler.south east) coordinate (c3se);
    \draw[groupbox] (c3nw) rectangle (c3se);
    \node[grouptitle] at ([xshift=0.3cm, yshift=-0.15cm]c3nw) {3. Execution Logic Container};
    \path ([xshift=-0.4cm, yshift=0.85cm]ucw.north west) coordinate (c4nw) ([xshift=0.4cm, yshift=-0.35cm]live.south east) coordinate (c4se);
    \draw[groupbox] (c4nw) rectangle (c4se);
    \node[grouptitle] at ([xshift=0.3cm, yshift=-0.15cm]c4nw) {4. Order Routing Container (Fast Loop)};
  \end{scope}
  \draw [arrow] (uci) -- (sc);
  \draw [arrow] (sc) -- (dtp);
  \draw [arrow] (dtp.south -| mmpub.north) -- (mmpub.north);
  \draw [arrow] (dtp.south -| execpub.north) -- (execpub.north);
  \draw [arrow] (dtp.south -| mmprod.north) -- (mmprod.north);
  \draw [arrow] (dtp.south -| execprod.north) -- (execprod.north);
  \draw [arrow] (mmpub.south) -- (reconciler.north -| mmpub.south);
  \draw [arrow] (execpub.south) -- (reconciler.north -| execpub.south);
  \draw [arrow] (mmprod.south) -- (reconciler.north -| mmprod.south);
  \draw [arrow] (execprod.south) -- (reconciler.north -| execprod.south);
  \draw [arrow] (reconciler) -- (ucw);
  \draw [arrow] (ucw.south) -- +(0,-0.4) -| (lob.north);
  \draw [arrow] (ucw.south) -- +(0,-0.4) -| (live.north);
\end{tikzpicture}
\caption{The Decoupled Verified Architecture, displaying the four execution containers and the dual-loop decoupling between slow macro pricing and fast verified order routing. Dashed components are proprietary and not part of the public artifact; the public VMS artifact provides the verified LOB core as a backtest simulator, binary ingestion, and the public strategy modules. FIX/SBE ingestion and the live exchange gateway belong to the reference architecture, not to VMS.}
\label{fig:decoupled_architecture}
\end{figure}

\begin{enumerate}
    \item \textbf{Hot Path (Fast Loop, Verified Kernel):} replays the feed through the extracted kernel, maintains order book depth and queue positions, and quotes. Each tick is one application of the verified transition function.
    \item \textbf{Cold Path (Slow Loop, Strategy Estimation):} re-estimates strategy parameters off the critical path---for example Avellaneda--Stoikov, Cartea--Jaimungal or Almgren--Chriss parameters~\cite{avellaneda2008,cartea2015,almgren2000}---and publishes each new immutable parameter record to the hot path. External strategies written in Python or other languages can instead be attached as a separate process speaking JSON over standard input/output.
\end{enumerate}

By connecting the two loops through single-writer atomic cells (\bcode{Atomic.t}), strategy updates never make the hot path wait on a lock.\footnote{``Lock-free'' is not ``pause-free'': OCaml~5's minor collections are stop-the-world across domains~\cite{sivaramakrishnan2020}, so allocation in the slow loop can pause the fast loop, and the kernel itself allocates. Per-message latency and pause times have not been measured.} The execution topologies used in production trading (monolithic inline engines, FPGA offload, decoupled loops) and the mechanisms for handing parameters from a slow to a fast path are compared in Supplementary Material Part~I (Appendix~A).

\subsection{Parameter Exchange Mechanics}

The parameter gateway between the cold and hot paths can be built from mutexes, sequence locks, read-copy update, ring buffers or inter-process pipes. In the public repository, \texttt{decoupled\_multicore\_runner.ml} connects two same-process OCaml~5 domains via a zero-allocation three-slot \bcode{Float.Array.t} and \bcode{Atomic.t} mailbox: the cold path writes a fresh parameter vector into the next slot and advances an atomic sequence counter, while the hot path samples the latest published slot on every tick. By default the mailbox exhibits latest-value semantics: intermediate updates may be overwritten if the analytical thread updates faster than market ticks arrive, and permitted staleness is unbounded. For deterministic backtests, \texttt{--replay-sync} instead waits on the published corridor sequence counter so each trigger consumes its own corridor update even when consecutive triggers share equal timestamps. Where OS-level GC isolation is required, a possible extension would move the analytical loop into a separate OS process communicating over POSIX shared memory; the public artifact implements same-process OCaml~5 domains. Appendices~A and~B give the full taxonomy of handoff substrates (Table~1) and the advantages and disadvantages of each mechanism.

\subsection{Quantitative Strategy Layer \& Microstructure Execution Algorithms}

It is essential to distinguish the systems architecture from the \emph{quantitative strategy layer}, the algorithms that compute quotes, inventory risk and execution trajectories. Keeping strategy logic in the unverified shell lets strategy developers iterate on algorithms without any risk to the verified book invariants. The public artifact implements passive market-making in the styles of Avellaneda--Stoikov~\cite{avellaneda2008} and Cartea--Jaimungal~\cite{cartea2015}, and directional execution in the styles of Almgren--Chriss~\cite{almgren2000}, TWAP and VWAP (Supplementary Material Part~I (Appendix~B.1)).

\subsection{Trusted Computing Base (TCB) \& Proof Boundary Specification}
\label{sec:tcb}

Establishing a precise boundary between the mechanically proven kernel and the trusted base is essential for evaluating safety claims. Table~\ref{tab:tcb} delineates every component of VMS by verification status.

\begin{table}[htbp]
\centering\scriptsize
\caption{What is proved, what is trusted, and what is only tested.}
\label{tab:tcb}
\begin{tabularx}{\textwidth}{>{\raggedright\arraybackslash}p{4.8cm} >{\raggedright\arraybackslash}p{2.2cm} X}
\toprule
\textbf{Component} & \textbf{Status} & \textbf{Notes} \\
\midrule
\bcode{process\_message\_valid} and supporting lemmas & Proved, no axioms & List-based kernel, under \bcode{ValidMessage}. \\
\texttt{tree\_run\_from\_\allowbreak empty\_refines} & Proved, no axioms & Trace refinement of the tree engine, up to \bcode{book\_equiv}; identical deltas; under \bcode{ValidTrace}. \\
\texttt{tree\_process\_\allowbreak message\_valid} & Proved, no axioms & \bcode{ValidTreeBook} preserved across all events. \\
\texttt{tree\_safe\_run\_valid}, \texttt{tree\_safe\_run\_\allowbreak is\_run\_of\_accepted} & Proved, no axioms & Guarded engine: invariant on arbitrary input; agrees with core on accepted messages. \\
\texttt{tree\_process\_message\_\allowbreak time\_priority} & Proved, no axioms & Arrival order inside each level. \\
\texttt{reduce\_liquidity\_\allowbreak delta\_sound} & Proved, no axioms & Delta of the reduced order, over the resolved target. \\
\texttt{tree\_check\_valid\_\allowbreak message\_correct} & Proved, no axioms & The extracted check decides \bcode{ValidMessage} on a \bcode{ValidTreeBook}. \\
\texttt{level\_fill\_soundness} (\bcode{AlgoBook.v}) & Proved, no axioms & Simulated-order fills at one level. \\
Provenance lemmas (\bcode{Provenance.v}) & Proved, no axioms & Lineage-chain bookkeeping. \\
\texttt{tree\_init\_from\_\allowbreak orders\_safe} (\bcode{TotalEngine.v}) & Proved, no axioms & Guarded snapshot initialization establishes \bcode{SafeTreeBook}, rejecting invalid or duplicate-ID snapshot records. \\
\texttt{tree\_safe\_run\_\allowbreak bounded} (\bcode{OverflowGuard.v}) & Proved, no axioms & Guarded replay preserves \bcode{BoundedBook} across traces from an empty book. \\
Whole development & \texttt{coqchk -o}: \emph{Axioms: <none>} & CI fails if any axiom or admitted lemma appears (Supplementary Material Part~II, Appendix~E). \\
\midrule
Rocq kernel, extraction & Trusted & \cite{letouzey2008}; cf.\ verified erasure~\cite{sozeau2020}. \\
Record and queue types identified with OCaml declarations & Trusted & \texttt{Extract Inductive} directives. \\
63-bit integers & Trusted & \bcode{OverflowGuard.v} proves guarded replay preserves \bcode{BoundedBook}; extraction mapping (\bcode{MachineInt.v} / \bcode{ExtrOcamlZInt}), intermediate expressions, and unchecked entry points remain trusted. \\
OCaml \texttt{Map}, compiler, runtime & Trusted & AVL map with machine-integer heights. \\
\midrule
\bcode{ValidMessage} on the input & Checked & Counted per dataset by \texttt{-audit-valid-messages} (Section~\ref{sec:anomalies}). \\
Preprocessor, CME converter, binary TVMS codec & Tested & Conformance tests; data-dependent behaviour. \\
Replay manifest, quality report, canonical events & Prototype & Wired into LOBSTER ingestion; CME converter uses Python without provenance (Section~\ref{sec:provenance}). \\
Multicore shell, strategy bridge & Tested & Not verified. \\
\bottomrule
\end{tabularx}
\end{table}

All limit order book state transitions and queue invariants reside within the mechanically verified boundary. The unverified shell handles file I/O, domain orchestration and strategy execution without any access to the kernel's state other than through the transition function. For auditability, VMS exports a machine-readable proof-coverage report (\bcode{data/tcb\_coverage\_report.json}) and runs \texttt{coqchk} in continuous integration.

\section{Dual-Representation Market Engine \& Size-Augmented Tree Refinement}
\label{sec:refinement}

The core data structures of VMS reconcile the simplicity required for formal reasoning with the algorithmic efficiency required for high-throughput replay. In traditional proof developments, a price level is modelled as a list of orders in time priority. Lists provide a simple domain for inductive proofs, but a cancellation on a list queue costs time linear in its length, because every later queue position must be shifted---exactly the kind of cost that makes extracted code slow. VMS resolves this tension with a dual representation: an abstract list-based specification queue, paired with an extracted, size-augmented $O(\log n)$ AVL-tree queue.

\subsection{Functional Order Book Representation}
\label{sec:model}

The market state is formalised in Rocq as a purely functional record. An order carries a unique identifier, a remaining size and a price, all unbounded integers ($\mathbb{Z}$). A price level stores the cached total volume at that price together with its queue, held in \emph{reverse} arrival order as a list of (identifier, position) pairs, where the position of an order is the volume queued ahead of it.

\begin{definition}[Order Book State]
The order book state is a triple $\mathcal{B} = (\mathcal{M}_{orders}, \mathcal{M}_{bids}, \mathcal{M}_{asks})$, where $\mathcal{M}_{orders} : \mathbb{Z} \rightharpoonup \text{Order}$ maps order identifiers to orders, and $\mathcal{M}_{bids}, \mathcal{M}_{asks} : \mathbb{Z} \rightharpoonup \text{PriceLevel}$ map prices to bid and ask levels. A level is a pair $(V, Q)$ of a cached total volume $V \in \mathbb{Z}$ and a queue $Q \in (\mathbb{Z}\times\mathbb{Z})^{*}$ of (identifier, position) pairs.
\end{definition}

All three maps are AVL trees, so lookups and updates take $O(\log n)$. The Rocq definitions, quoted mechanically from the sources at commit \codecommit{} (Supplementary Material Part~II, Appendix~F), are:

\begin{lstlisting}[language=Rocq]
Definition order_queue := list (Z * Z).

Record price_level : Type := {
  total_volume : Z;
  queue_rev : order_queue
}.

Record t : Type := {
  orders : OrderMap.t order;
  bids : PriceMap.t price_level;
  asks : PriceMap.t price_level
}.
\end{lstlisting}

Messages carry an event type, a side, a timestamp and an order (Supplementary Material Part~II, Appendix~E). LOBSTER event codes 1--7 map to \bcode{Submit}, \bcode{Cancel} (partial), \bcode{Delete}, \bcode{ExecuteVisible}, \bcode{ExecuteHidden}, \bcode{CrossTrade} and \bcode{TradingHalt}~\cite{huang2011}. The transition function \bcode{process\_message} dispatches on the event type:

\begin{lstlisting}[language=Rocq]
Definition process_message (book : t) (msg : message) : (t * queue_position_delta) :=
  let default_delta := {| delta_side := msg.(direction); delta_price := msg.(order_val).(price); delta_val := 0%Z; start_queue_position := 0%Z |} in
  match msg.(event_type_val) with
  | Submit => (process_initial_order book msg, default_delta)
  | Cancel => reduce_liquidity book msg
  | Delete => reduce_liquidity book msg
  | ExecuteVisible => reduce_liquidity book msg
  | ExecuteHidden => reduce_liquidity book msg
  | _ => (book, default_delta)
  end.
\end{lstlisting}

\begin{itemize}
  \item \textbf{Submit} appends the order to the back of its price level, recording its position as the level's current total volume, and adds it to the order map. It does not match against the opposite side: VMS replays the exchange's own record of executions rather than recomputing them.
  \item \textbf{Cancel, Delete, ExecuteVisible} locate the target order \emph{by identifier} (Section~\ref{sec:orderid}), decide whether the reduction is full (always for \bcode{Delete}; otherwise when the message size is at least the resting size), and apply it through \bcode{filter\_and\_shift}. In a partial cancellation (\bcode{Cancel}), the target order keeps its place in the queue and shrinks by the removed quantity $r$; in accordance with \bcode{filter\_and\_shift}, every resting order queued behind the target moves forward by $r$, maintaining queue positions as exact running sums of resting sizes ahead. In a full cancellation or execution (\bcode{Delete}, \bcode{ExecuteVisible}), the target order leaves the queue, and every subsequent order moves forward by the target's entire resting size.
  \item \textbf{ExecuteHidden} evaluates to $(\mathcal{B}, 0)$, leaving the visible book unchanged: hidden executions consume non-displayed liquidity that was never visible in the public queue.
  \item \textbf{CrossTrade, TradingHalt} and unknown codes are explicit no-ops returning $(\mathcal{B}, 0)$.
\end{itemize}

The heart of queue-position tracking is \bcode{filter\_and\_shift}. It walks the queue front to back: orders before the target keep their positions, the target is kept (partial reduction) or dropped (full), and every order after it moves forward by the removed quantity.

\begin{lstlisting}[language=Rocq]
Fixpoint filter_and_shift (oid : Z) (remove_qty : Z) (is_full_remove : bool)
                          (queue : order_queue) (acc : order_queue)
                          (delta : Z) (start_pos : Z) : (order_queue * Z * Z) :=
  match queue with
  | nil => (acc, delta, start_pos)
  | (q_oid, q_pos) :: rest =>
      if Z.eqb q_oid oid then
        let next_delta := Z.opp remove_qty in
        let next_acc := if is_full_remove then acc else (q_oid, q_pos) :: acc in
        filter_and_shift oid remove_qty is_full_remove rest next_acc next_delta q_pos
      else
        filter_and_shift oid remove_qty is_full_remove rest ((q_oid, (q_pos + delta)%Z) :: acc) delta start_pos
  end.
\end{lstlisting}

\paragraph{Worked example.} A level holds $O_1$ (size 10, position 0), $O_2$ (size 20, position 10) and $O_3$ (size 15, position 30). A partial cancel of 5 units of $O_2$ leaves $O_1$ at 0 and $O_2$ at 10 (now size 15), and moves $O_3$ to $30-5=25$. An engine that spliced $O_2$'s volume out without shifting would leave $O_3$ at 30, and every strategy querying its queue position would read a stale value; the invariant of Section~\ref{sec:invariants} makes the shift obligatory.

\subsection{Two-Tier Refinement Architecture}

To achieve $O(\log n)$ queue operations while keeping proofs simple, VMS separates specification from implementation in two tiers. At the specification level, a price-level queue is the list \bcode{queue\_rev} above: additions prepend to the head in $O(1)$, and a reduction reverses the queue and applies \bcode{filter\_and\_shift} in $O(n)$.

At the implementation level, VMS replaces the list with a size-augmented AVL tree. While AVL tree rebalancing is verified to preserve queue flattening (\bcode{flat\_balance}), logarithmic height bounds are not mechanically proved in Rocq; the $O(\log n)$ complexity is an algorithmic design property rather than a verified complexity certificate. Nodes are keyed by an arrival sequence number and store the node's height, its order identifier, its order size $s_{node}$, and the subtree volume $W_{node}$, defined recursively by
\begin{equation}
W_{node} = s_{node} + W_{left} + W_{right}, \qquad W_{\text{Leaf}} = 0,
\end{equation}
where $W_{left}$ and $W_{right}$ are the subtree volumes of the node's children. The position of an order is the total volume of everything to its left in the in-order traversal, which the augmented weights yield in $O(\log n)$ without traversing the queue. A map from identifiers to sequence numbers locates an order:

\begin{lstlisting}[language=Rocq]
Inductive tree : Type :=
  | Leaf
  | Node (h key oid sz sum_sz : Z) (l r : tree).

Record queue_t : Type := {
  q_tree : tree;
  id_to_seq : seq_map;
  next_seq : Z
}.

Definition tree_size (tr : tree) : Z :=
  match tr with
  | Leaf => 0%Z
  | Node _ _ _ _ sum_sz _ _ => sum_sz
  end.

Definition make_node (key oid sz : Z) (l r : tree) : tree :=
  let h := (1 + Z.max (height l) (height r))%Z in
  let sum_sz := (sz + tree_size l + tree_size r)%Z in
  Node h key oid sz sum_sz l r.
\end{lstlisting}

\subsection{Homomorphism Proofs}

To guarantee that replacing list queues with size-augmented trees introduces no discrepancy, we define an abstraction function $\pi$ (\bcode{queue\_rev\_list}) that traverses a tree in order and reconstructs the (identifier, position) list from subtree volumes (Supplementary Material Part~II, Appendix~E). The tree invariant \bcode{ValidQueue} (in \bcode{SizeAugmentedQueueInvariants.v}, re-exported by the \bcode{SizeAugmentedQueueProofs.v} facade; not to be confused with the list invariant of the same name) requires the binary-search-tree property on sequence numbers, consistent subtree volumes, sequence numbers below \bcode{next\_seq}, and an identifier map that agrees exactly with the tree. Enqueuing and cancelling commute with $\pi$:

\begin{theorem}[Enqueue and Cancel Homomorphism, \bcode{SizeAugmentedQueueFIFO.v}]
\label{thm:refine}
For every tree queue $T$ satisfying the tree \bcode{ValidQueue}, every order identifier $id$ and size $s$,
\begin{equation}
\pi(\bcode{tree\_enqueue}(id, s, T)) = \bcode{list\_enqueue}(id,\ W(T),\ s,\ \pi(T)),
\end{equation}
and, for every removed quantity $r$ and flag $f$ (full or partial removal) such that a full removal removes exactly the resting size of $id$,
\begin{equation}
\pi(\bcode{tree\_cancel}(id, r, f, T)) = \bcode{list\_cancel}(id, r, f, \pi(T)),
\end{equation}
with identical position deltas and start positions:
\begin{lstlisting}[language=Rocq]
Theorem tree_enqueue_equiv : forall (q : queue_t) (oid sz : Z),
  ValidQueue q ->
  queue_rev_list (SizeAugmentedQueue.enqueue oid sz q) = MarketBook.enqueue oid (tree_size q.(q_tree)) sz (queue_rev_list q).

Theorem tree_cancel_equiv : forall (q : queue_t) (oid remove_qty : Z) (is_full_remove : bool),
  ValidQueue q ->
  (* A full removal must remove exactly the resting quantity (MarketBook always
     passes the order's size when is_full_remove = true). Without this the
     theorem is false; see TreeCancelCounterexample.v. *)
  (is_full_remove = true -> forall seq,
     SizeAugmentedQueue.OrderMap.find oid (id_to_seq q) = Some seq ->
     tree_sz_at (q_tree q) seq = Some remove_qty) ->
  let '(q', delta, start_pos) := SizeAugmentedQueue.cancel oid remove_qty is_full_remove q in
  let '(l', delta_l, start_pos_l) := MarketBook.cancel_queue oid remove_qty is_full_remove (queue_rev_list q) in
  queue_rev_list q' = l' /\ delta = delta_l /\ start_pos = start_pos_l.
\end{lstlisting}
\end{theorem}

The size proviso is necessary: without it the cancellation equation is false, and \bcode{TreeCancelCounterexample.v} proves its negation without axioms (Supplementary Material Part~II, Appendix~E). It costs nothing in VMS, because \bcode{get\_target\_order\_details} always passes the resting size for full removals.

\paragraph{Proof technique.} Both equations are proved via an in-order \emph{flattening} of the tree into a list of (key, identifier, size) triples. The traversal used by $\pi$ equals positions computed along the flattening (\bcode{go\_flat}); AVL rebalancing preserves the flattening (\bcode{flat\_balance}); \bcode{update\_size\_tree} and \bcode{delete\_tree} change exactly the target triple under the BST property (\bcode{flat\_update}, \bcode{flat\_delete}); and under uniqueness the target splits the flattening into a prefix and suffix not containing its identifier (\bcode{flat\_decompose}). The list-side behaviour of \bcode{filter\_and\_shift} on such a split then gives both equations. Balance invariants play no role in correctness, only in complexity.

\subsection{Trace Refinement, Guarded Rejection and Time Priority}

\paragraph{Trace refinement.} \bcode{TreeBook.v} defines the transition function \bcode{tree\_process\_message} directly over size-augmented trees, mirroring \bcode{process\_message} definition for definition. \bcode{TreeRefinement.v} relates the two engines through an abstraction function and an invariant:

\begin{lstlisting}[language=Rocq]
Definition abs_level (l : tree_level) : MarketBook.price_level :=
  {| total_volume := tl_volume l; queue_rev := queue_rev_list (tl_queue l) |}.

Definition TreeLevelOK (l : tree_level) : Prop :=
  TreeValidQueue (tl_queue l) /\ tl_volume l = tree_size (q_tree (tl_queue l)).

Definition LevelsOK (m : PM.t tree_level) : Prop :=
  forall p l, PM.find p m = Some l -> TreeLevelOK l.

Definition abs_book (tb : tree_book) : MarketBook.t :=
  {| orders := tb_orders tb;
     bids := PM.map abs_level (tb_bids tb);
     asks := PM.map abs_level (tb_asks tb) |}.

Definition ValidTreeBook (tb : tree_book) : Prop :=
  ValidBook (abs_book tb) /\ LevelsOK (tb_bids tb) /\ LevelsOK (tb_asks tb).

Definition book_equiv (b1 b2 : MarketBook.t) : Prop :=
  orders b1 = orders b2 /\ PM.Equal (bids b1) (bids b2) /\ PM.Equal (asks b1) (asks b2).

Fixpoint tree_run (tb : tree_book) (msgs : list message) : tree_book :=
  match msgs with
  | [] => tb
  | m :: ms => tree_run (fst (tree_process_message tb m)) ms
  end.

Fixpoint ValidTrace (tb : tree_book) (msgs : list message) : Prop :=
  match msgs with
  | [] => True
  | m :: ms => ValidMessage (abs_book tb) m /\ ValidTrace (fst (tree_process_message tb m)) ms
  end.

Fixpoint list_run (b : MarketBook.t) (msgs : list message) : MarketBook.t :=
  match msgs with
  | [] => b
  | m :: ms => list_run (fst (MarketBook.process_message b m)) ms
  end.

Fixpoint tree_deltas (tb : tree_book) (msgs : list message) : list queue_position_delta :=
  match msgs with
  | [] => []
  | m :: ms => snd (tree_process_message tb m) :: tree_deltas (fst (tree_process_message tb m)) ms
  end.

Fixpoint list_deltas (b : MarketBook.t) (msgs : list message) : list queue_position_delta :=
  match msgs with
  | [] => []
  | m :: ms => snd (MarketBook.process_message b m) :: list_deltas (fst (MarketBook.process_message b m)) ms
  end.
\end{lstlisting}

\bcode{abs\_book} replaces every tree queue by the list it represents. \bcode{ValidTreeBook} says that the abstracted book satisfies \bcode{ValidBook}, that every level's tree satisfies the tree \bcode{ValidQueue}, and that each level's cached volume equals its tree's total size. \bcode{book\_equiv} is equality of the order maps together with agreement of the bid and ask maps at every price (not syntactic equality of the AVL maps, whose shape depends on insertion history). \bcode{ValidTrace} requires each message to satisfy \bcode{ValidMessage} for the book it is applied to.

\begin{theorem}[Trace Refinement, \bcode{TreeRefinement.v}]
\label{thm:trace_refine}
One step of the tree engine, abstracted, is \bcode{book\_equiv} to one step of the list specification on the abstracted book and returns the same delta; \bcode{ValidTreeBook} is preserved; and along every valid trace from the empty book the two engines end in \bcode{book\_equiv} books and emit identical sequences of queue-position deltas:
\begin{lstlisting}[language=Rocq]
Theorem tree_process_message_refines : forall tb msg,
  ValidTreeBook tb ->
  ValidMessage (abs_book tb) msg ->
  book_equiv (abs_book (fst (tree_process_message tb msg)))
             (fst (MarketBook.process_message (abs_book tb) msg)) /\
  snd (tree_process_message tb msg) = snd (MarketBook.process_message (abs_book tb) msg).

Theorem tree_process_message_valid : forall tb msg,
  ValidTreeBook tb ->
  ValidMessage (abs_book tb) msg ->
  ValidTreeBook (fst (tree_process_message tb msg)).

Corollary tree_run_from_empty_refines : forall msgs,
  ValidTrace tree_empty msgs ->
  book_equiv (abs_book (tree_run tree_empty msgs)) (list_run MarketBook.empty msgs) /\
  tree_deltas tree_empty msgs = list_deltas MarketBook.empty msgs.

Theorem tree_process_message_delta_sound : forall tb msg oid qty full,
  ValidTreeBook tb ->
  ValidMessage (abs_book tb) msg ->
  (event_type_val msg = Cancel \/ event_type_val msg = Delete \/ event_type_val msg = ExecuteVisible) ->
  tree_get_target_order_details tb msg = (Some oid, qty, full) ->
  let delta := snd (tree_process_message tb msg) in
  exists ord lvl,
    OM.find oid (tb_orders tb) = Some ord /\
    PM.find (price ord) (side_map (abs_book tb) (direction msg)) = Some lvl /\
    In (oid, start_queue_position delta) (rev (queue_rev lvl)) /\
    delta_val delta = (- qty)%Z /\
    delta_price delta = price ord /\
    delta_side delta = direction msg.
\end{lstlisting}
\end{theorem}

Because \bcode{TreeBook.tree\_process\_message} is itself the extracted function, no queue operation is substituted at extraction time (Section~\ref{sec:extraction}).

\paragraph{Delta soundness.} \bcode{DeltaSoundness.v} proves that for a valid \bcode{Cancel}, \bcode{Delete} or \bcode{ExecuteVisible} whose target resolves to an order and a quantity, the returned delta removes exactly that quantity, reports the target's own position in its queue, and carries the target's price and the message side.\footnote{The theorem is stated over the \emph{resolved} target. The corresponding statement over the message's own identifier and size is false when the identifier is unknown and the anonymous fallback applies; \bcode{DeltaSoundCounterexample.v} proves its negation (Supplementary Material Part~II, Appendix~E).}

\paragraph{Guarded rejection and robustness to arbitrary input.} \bcode{TotalEngine.v} wraps the transition function in a verified check of the precondition, \bcode{tree\_check\_cheap}, and drops invalid messages as explicit no-ops. Starting from any safe book, including the empty book, the guarded engine preserves \bcode{ValidTreeBook} on \emph{arbitrary} input (\bcode{tree\_safe\_run\_valid}) and agrees with the core engine on every accepted message (\bcode{tree\_safe\_run\_is\_run\_of\_accepted}). The guard is an ordinary extracted function of the book and the message, so it can equally sit in front of a hand-written engine. However, when deploying against raw exchange feeds, external adapter logic is required to normalise transport records, map venue identifiers, and decode binary structures before presenting messages to the guard.

\paragraph{Time priority inside a price level.} \bcode{ValidQueue} fixes positions as prefix sums of sizes but does not by itself say that arrival order is preserved. \bcode{TimePriority.v} proves it: new orders join strictly at the back of the queue (\bcode{enqueue\_ids}), reductions remove the target without disturbing the relative order of survivors (\bcode{cancel\_queue\_ids}), and \bcode{tree\_process\_message\_time\_priority} transfers this to the extracted tree engine for whole steps. At most one order leaves a level, and it must be the message's target; at most one order joins, and it must be the incoming order, fresh to the level. Duplication and spurious purging of orders are thereby ruled out.

\section{Mechanised Invariants \& Top-Level Proof Strategy}
\label{sec:invariants}

The core safety guarantees of VMS are established by formalising level-specific and global inductive invariants in Rocq and proving that message processing preserves them across all execution paths.

\subsection{Invariant Formalisation}

Order book correctness requires consistency at three levels: the queue (\bcode{ValidQueue}), the price level (\bcode{ValidLevel}) and the whole book (\bcode{ValidBook}). Write $Q = [(id_1, p_1), \dots, (id_k, p_k)]$ for a queue in arrival order and $s(id)$ for the size of order $id$ in $\mathcal{M}_{orders}$.

\begin{definition}[Valid Queue]
$Q$ satisfies \bcode{ValidQueue} if every queued identifier is present in $\mathcal{M}_{orders}$ and every position is the running sum of the sizes ahead of it:
\begin{equation}
p_j = \sum_{i<j} s(id_i), \qquad j = 1,\dots,k.
\end{equation}
\end{definition}

\begin{definition}[Valid Price Level]
A level $(V, Q)$ at price $P$ satisfies \bcode{ValidLevel} if $Q$ satisfies \bcode{ValidQueue}, its identifiers are mutually distinct (\bcode{NoDup\_OIDs}), the cached volume equals the queued volume, $V = \sum_{i} s(id_i)$, and every queued order has price $P$.
\end{definition}

\begin{definition}[Valid Order Book]
$\mathcal{B}$ satisfies \bcode{ValidBook} if every level in $\mathcal{M}_{bids}$ and every level in $\mathcal{M}_{asks}$ satisfies \bcode{ValidLevel} at its own price.
\end{definition}

In Rocq:

\begin{lstlisting}[language=Rocq]
Fixpoint queue_volume (orders_map : OrderMap.t order) (q : order_queue) : Z :=
  match q with
  | nil => 0%Z
  | (oid, _) :: rest =>
      match OrderMap.find oid orders_map with
      | Some ord => (ord.(size) + queue_volume orders_map rest)%Z
      | None => queue_volume orders_map rest
      end
  end.

Fixpoint ValidQueue (orders_map : OrderMap.t order) (q : order_queue) (lower_bound : Z) : Prop :=
  match q with
  | nil => True
  | (oid, q_pos) :: rest =>
      (lower_bound = q_pos)%Z /\
      exists ord, OrderMap.find oid orders_map = Some ord /\
      ValidQueue orders_map rest (q_pos + ord.(size))%Z
  end.

Fixpoint NoDup_OIDs (q : order_queue) : Prop :=
  match q with
  | nil => True
  | (oid, _) :: rest => ~ In oid (map fst rest) /\ NoDup_OIDs rest
  end.

Definition ValidLevel (orders_map : OrderMap.t order) (lvl : price_level) (lvl_price : Z) : Prop :=
  ValidQueue orders_map (rev lvl.(queue_rev)) 0 /\
  NoDup_OIDs (rev lvl.(queue_rev)) /\
  queue_volume orders_map (rev lvl.(queue_rev)) = lvl.(total_volume) /\
  (forall oid q_pos, In (oid, q_pos) (rev lvl.(queue_rev)) -> exists ord, OrderMap.find oid orders_map = Some ord /\ price ord = lvl_price).

Definition ValidBook (book : t) : Prop :=
  (forall price lvl, PriceMap.find price book.(bids) = Some lvl -> ValidLevel book.(orders) lvl price) /\
  (forall price lvl, PriceMap.find price book.(asks) = Some lvl -> ValidLevel book.(orders) lvl price).
\end{lstlisting}

\bcode{ValidBook} is a per-level invariant. Price levels are maintained in sorted order by the AVL tree map over price keys. In contrast, the absence of crossed books ($\text{best bid} < \text{best ask}$) is an upstream microstructure property enforced by the exchange's matching engine, which the reconstruction kernel replays rather than re-performs (Section~\ref{sec:scope}).

Messages are processed under the precondition \bcode{ValidMessage} (\bcode{ValidActiveMessage} for active events). As formalised in \bcode{MarketBookProofs.v} over \bcode{ListBook.v} (re-exported by the \bcode{MarketBook.v} facade), for all active events it requires that the message order size is non-negative ($0 \le s$). In addition, for \bcode{Submit}, it requires a fresh identifier not currently present in the book's order map. For reductions other than hidden executions, it requires that the target order exists in the order map, has non-negative resting size ($0 \le ord.\mathit{size}$), is queued at its price level on the message's side, and is not queued on the opposite side:

\begin{lstlisting}[language=Rocq]
Definition ValidActiveMessage (book : t) (msg : message) : Prop :=
  (0 <= msg.(order_val).(size))%Z /\
  match msg.(event_type_val) with
  | ExecuteHidden => True
  | Submit => OrderMap.find msg.(order_val).(id) book.(orders) = None
  | _ => match get_target_order_details book msg with
         | (Some oid, qty, is_full) =>
             exists ord, OrderMap.find oid book.(orders) = Some ord /\
             (0 <= ord.(size))%Z /\
             match msg.(direction) with
             | Sell => exists lvl, PriceMap.find ord.(price) book.(asks) = Some lvl /\ In oid (map fst (rev lvl.(queue_rev))) /\
                                   (forall p l, PriceMap.find p book.(bids) = Some l -> ~ In oid (map fst (rev l.(queue_rev))))
             | Buy => exists lvl, PriceMap.find ord.(price) book.(bids) = Some lvl /\ In oid (map fst (rev lvl.(queue_rev))) /\
                                   (forall p l, PriceMap.find p book.(asks) = Some l -> ~ In oid (map fst (rev l.(queue_rev))))
             end
         | (None, _, _) => False
         end
  end.

Definition ValidMessage (book : t) (msg : message) : Prop :=
  match msg.(event_type_val) with
  | Unknown | CrossTrade | TradingHalt => True
  | _ => ValidActiveMessage book msg
  end.
\end{lstlisting}

\subsection{Top-Level Safety Theorem}

\begin{theorem}[Top-Level Preservation, \bcode{process\_message\_valid}, \bcode{MarketBookProofs.v}]
\label{thm:top}
For every book $\mathcal{B}$ and message $m$,
\begin{equation}
\bcode{ValidBook}(\mathcal{B}) \wedge \bcode{ValidMessage}(\mathcal{B}, m) \implies \bcode{ValidBook}(\bcode{process\_message}(\mathcal{B}, m)).
\end{equation}
\begin{lstlisting}[language=Rocq]
Theorem process_message_valid :
  forall (book : t) (msg : message),
  ValidBook book ->
  ValidMessage book msg ->
  let '(new_book, _) := process_message book msg in
  ValidBook new_book.
\end{lstlisting}
\end{theorem}

\begin{proof}[Proof sketch]
By case analysis on the event type. For \bcode{Submit}, \bcode{process\_initial\_order\_valid} shows that inserting a fresh order at the back of its level preserves validity. For the three reduction events, \bcode{reduce\_liquidity\_valid} rests on \bcode{apply\_queue\_reduction\_valid}, which shows that the reduced level stays valid, and on \bcode{ValidLevel\_other}, which shows that levels not containing the target remain valid after the order map is updated (Section~\ref{sec:orderid}). Within the reduced level, \bcode{filter\_and\_shift\_preserves\_elements} shows that untargeted orders survive with their identities. The base case is \bcode{empty\_book\_valid}. \bcode{Print Assumptions process\_message\_valid} reports \emph{Closed under the global context}.
\end{proof}

\paragraph{Safety versus functional progress.} Theorem~\ref{thm:top} proves invariant preservation: every step from a valid book produces a valid book. Invariant preservation is a safety property; by itself, an engine that dropped every message as a no-op would trivially satisfy it, as an already-valid book remains valid if left untouched. Functional progress is partially established by delta soundness (\bcode{reduce\_liquidity\_delta\_sound}) and time-priority preservation (\bcode{tree\_process\_message\_time\_priority}), which proves that at most one order is added or removed per event and arrival order inside price levels is maintained. Proving complete per-step functional effect lemmas (e.g., that an accepted submission strictly increments level volume and appends the specific order, rather than just preserving invariants) is not currently mechanised in Rocq and represents an area for future work.

\subsection{What is and is not verified}
\label{sec:scope}
\begin{itemize}
  \item \textbf{Verified:} preservation of \bcode{ValidBook} under \bcode{ValidMessage}; trace refinement and invariant preservation of the extracted tree engine; totality and snapshot-initialization soundness of the guarded engine on arbitrary input (\bcode{TotalEngine.v}); host-width \bcode{BoundedBook} preservation under guarded replay (\bcode{OverflowGuard.v}); delta soundness; time priority inside levels; a decision procedure for \bcode{ValidMessage}; fill soundness for simulated strategy orders at a level (Supplementary Material Part~II, Appendix~E.6); lineage properties of the provenance module. Within the tree queue, bidirectional reverse-index consistency between the identifier map and AVL queue nodes is verified in both directions; empty levels are removed upon order exhaustion; and AVL tree rotations (\bcode{balance}) are verified to preserve augmented subtree volumes and binary search order.
  \item \textbf{Upstream exchange properties:} matching of marketable orders, absence of crossed books and inter-level price--time priority are enforced by the venue's matching engine and arrive as inputs in the feed.
  \item \textbf{Unmodelled operations:} destructive order book snapshot replacement (bulk clearing and state substitution) is not modelled in the core transition relation, which operates strictly on incremental delta streams.
  \item \textbf{Trusted:} Rocq's kernel and extraction, the extraction directives, OCaml 63-bit integer extraction semantics (\bcode{MachineInt.v} / \bcode{ExtrOcamlZInt}), intermediate arithmetic expressions, and unchecked entry points (despite \bcode{OverflowGuard.v} bounding \bcode{BoundedBook} on guarded replay), the OCaml compiler and runtime, the preprocessors and binary TVMS codec, and the multicore shell (Table~\ref{tab:tcb}).
\end{itemize}

\subsection{Theorem-to-Code Mapping}

Table~\ref{tab:theorem_mapping} maps each principal theorem to the extracted OCaml function it is about; Supplementary Material Part~II, Appendix~F gives file and line for every listing and extracted function.

\begin{table}[htbp]
\centering\scriptsize
\setlength{\tabcolsep}{4pt}
\renewcommand{\bcode}[1]{\texttt{#1}}\renewcommand{\_}{\textunderscore\allowbreak}
\caption{Mapping between mechanised Rocq theorems and extracted OCaml functions.}
\label{tab:theorem_mapping}
\begin{tabularx}{\textwidth}{>{\raggedright\arraybackslash}X >{\raggedright\arraybackslash}X >{\raggedright\arraybackslash}p{3.4cm}}
\toprule
\textbf{Rocq theorem} & \textbf{Extracted OCaml function} & \textbf{Proof file} \\
\midrule
\bcode{process\_message\_valid} & specification of \bcode{tree\_process\_message} (via refinement) & \bcode{MarketBookProofs.v} \\
\bcode{tree\_enqueue\_equiv}, \bcode{tree\_cancel\_equiv} & \bcode{SizeAugmentedQueue.\allowbreak enqueue}, \bcode{cancel} & \bcode{SizeAugmented\allowbreak QueueFIFO.v} \\
\bcode{tree\_run\_from\_empty\_refines}, \bcode{tree\_process\_message\_valid} & \bcode{tree\_process\_message} & \bcode{TreeRefinement.v} \\
\bcode{tree\_safe\_run\_valid}, \bcode{tree\_safe\_run\_is\_run\_of\_accepted}, \bcode{tree\_init\_from\_orders\_safe} & \bcode{tree\_safe\_process\_message} & \bcode{TotalEngine.v} \\
\bcode{bounded\_step}, \bcode{tree\_safe\_run\_bounded} & \bcode{no\_overflow\_check} / \bcode{tree\_safe\_process\_message} & \bcode{OverflowGuard.v} \\
\bcode{tree\_check\_valid\_message\_correct} & \bcode{tree\_check\_valid\_message} & \bcode{ValidMessageDecider.v} \\
\bcode{tree\_process\_message\_time\_priority} & \bcode{tree\_process\_message} & \bcode{TimePriority.v} \\
\bcode{reduce\_liquidity\_delta\_sound} & \bcode{tree\_reduce\_liquidity} & \bcode{DeltaSoundness.v} \\
\bcode{level\_fill\_soundness} & \bcode{match\_execution\_level} & \bcode{AlgoBook.v} \\
\bcode{lineage\_root\_immutable}, \bcode{prefix\_history\_preserved} & \bcode{append\_record} & \bcode{Provenance.v} \\
\bottomrule
\end{tabularx}
\end{table}

\section{Empirical Microstructure Feed Anomalies, Information Asymmetry \& Snapshot Recalibration}
\label{sec:fidelity}

Order book feeds from equity and futures venues contain structural anomalies and information gaps that break simplified matching assumptions. In this section we construct a taxonomy of simulation discrepancies, formalise the information filtration gap ($\mathcal{I}_{\text{public}} \subset \mathcal{I}_{\text{exchange}}$), analyse the anomalies of LOBSTER equity and CME futures feeds, describe Order-ID targeted matching, and discuss snapshot recalibration and data provenance.

\subsection{Taxonomy of Order Book Simulation Discrepancies}

To evaluate engine fidelity rigorously, we distinguish three sources of simulation discrepancy:

\begin{enumerate}
    \item \textbf{Engine State Drift ($\mathcal{D}_{\text{engine}}$):} the implementation violates its own specification---cached level volumes fail to match the sum of queued sizes, identifiers dangle, positions are not shifted. Under \bcode{ValidMessage}, Theorems~\ref{thm:top} and~\ref{thm:trace_refine} rule this out; on arbitrary input, the guarded engine rules it out by rejecting what it cannot process.
    \item \textbf{External Market Data Drift ($\mathcal{D}_{\text{market}}$):} the public feed does not determine the exchange's state. This is not an engine flaw but a data artefact with two main causes:
    \begin{itemize}
        \item \textit{Depth truncation:} restricting a feed to $K$ price levels omits resting liquidity beyond the visible window; as prices move, unobserved orders enter the top $K$ levels without explicit \bcode{Submit} records.
        \item \textit{Temporal start truncation:} starting mid-session requires seeding the book with anonymous liquidity, whose later cancellations cannot be matched by identifier.
    \end{itemize}
    Starting from the pre-market with a full-depth file avoids both, which is why the replay of Section~\ref{sec:fulldepth} starts at 06:55 from an empty book.
    \item \textbf{Algorithmic Queue Mismatch ($\mathcal{D}_{\text{algo}}$):} the fills of simulated (``ghost'') strategy orders depend on information the exchange has and the feed lacks, so fill times are estimates.
\end{enumerate}

The value of verification here is to remove the first term from the diagnosis, so that the remaining discrepancies can be attributed to data.

\subsection{Information Filtration Asymmetry \& Passive Fill Estimation}

A fundamental constraint in order book simulation is the information gap between the exchange's matching engine and public feeds. The matching engine operates under a complete information set $\mathcal{I}_{\text{exchange}}$, whereas any simulator of public data must condition on a strictly smaller set $\mathcal{I}_{\text{public}} \subset \mathcal{I}_{\text{exchange}}$. In historical simulation, trades have already been executed by the exchange, so re-executing the matching engine locally would duplicate executions and contradict exchange ground truth; VMS instead tracks resting liquidity, exact queue positions and volume consistency from venue-reported events.

The exchange information set contains order attributes deliberately omitted from public feeds:
\begin{enumerate}
    \item \textbf{Minimum execution quantity (\bcode{MinQty}):} an aggressive order with a minimum quantity may skip smaller resting orders at the head of a queue to execute against a larger order behind them. The public feed reports only the resulting execution, and a simulator conditioning on $\mathcal{I}_{\text{public}}$ would wrongly credit a fill to a simulated order at the front.
    \item \textbf{Iceberg reserves and hidden liquidity:} hidden executions (LOBSTER event~5) and reserve replenishment execute without prior visible queue allocation, shifting the true priority of passive orders.
    \item \textbf{Order-handling attributes:} immediate-or-cancel and fill-or-kill flags, routing instructions and the exchange's own arrival order at sub-feed resolution are unobservable.
\end{enumerate}

Consequently, while VMS reconstructs the \emph{visible} book exactly from a full-depth feed, passive-fill allocation for simulated orders is an estimation problem under incomplete information. Queue position from a verified reconstruction is an input to that estimate, not its answer. For the estimate itself, \bcode{AlgoBook.v} proves that when an execution at a level is allocated across simulated orders, the total filled never exceeds the executed volume, no order's queue position increases, and an order fills only if it lies inside the executed range on the matching side and price (Supplementary Material Part~II, Appendix~E.6).

\subsection{Microstructure Feed Anomalies}
\label{sec:anomalies}

LOBSTER and CME order-by-order feeds convert raw exchange events into structured records. Several exchange-level behaviours cause discrepancies when they are parsed by a deterministic simulator:
\begin{enumerate}
    \item \textbf{Executions without visible submissions (event~4):} aggressive orders that execute on arrival never appear as submissions; event~4 identifies the \emph{resting} order that traded. An engine that tried to match the aggressive order itself would double-count. VMS applies executions to the resting side only.
    \item \textbf{Hidden and off-book executions (event~5):} event~5 consumes liquidity that the visible book never held; applying it to visible queues would drive their volumes negative. VMS treats it as a no-op on the visible book.
    \item \textbf{Venue-specific liquidity and modifications:} futures venues publish liquidity that does not correspond to resting outright orders, such as implied liquidity across calendar spreads. The CME converter maps only add, cancel, modify and fill records of outright orders onto engine events. For Databento Market-by-Order (MBO) feeds, size-down modifications retain queue priority and are mapped to partial \bcode{Cancel}; price changes or size-up modifications forfeit priority and are mapped to \bcode{Delete} followed by \bcode{Submit}. LOBSTER feeds contain no native modify events.
    \item \textbf{Minimum-quantity skipping:} as described above, executions may reach orders behind the head of the queue; Order-ID targeted matching (Section~\ref{sec:orderid}) handles this.
\end{enumerate}

The LOBSTER preprocessor maps venue codes one-to-one onto engine events; it neither synthesises nor drops records. LOBSTER provides companion orderbook files recording the order book state after every message rather than periodic snapshots, allowing downstream validators to verify reconstructed price-level depth against exchange-reported states.

\paragraph{Precondition validity on real feeds.} Every theorem about the core engine assumes \bcode{ValidMessage}. To make feed validity checkable rather than assumed, \bcode{tree\_check\_valid\_message} is extracted alongside the engine and proved to decide \bcode{ValidMessage} on any \bcode{ValidTreeBook}; \texttt{main.exe -audit-valid-messages} applies it to every message.\footnote{The audit scans every level on the opposite side of the book, so it is an offline check and is not part of the measured runs.} On the full-depth AAPL day of Section~\ref{sec:fulldepth}, all 5{,}582{,}652 messages pass, so the theorems cover that run from the empty book to the end. One day of CME E-mini S\&P~500 futures in order-by-order form (22{,}549{,}156 messages after conversion, including the venue's start-of-day snapshot) also passes in full. On a depth-limited 20-level AAPL day, 2{,}975 of 492{,}059 messages fail (1{,}649 \bcode{Delete}, 1{,}298 \bcode{ExecuteVisible}, 28 \bcode{Cancel}): every one is a reduction of an order that entered the visible range without a submission message, which is exactly what depth truncation produces. The guarded engine processes that stream in full without state corruption.

\subsection{Order-ID Targeted Matching}
\label{sec:orderid}

To handle non-FIFO reductions caused by minimum-quantity skipping, iceberg replenishment and out-of-order cancellations, VMS implements Order-ID targeted matching (\bcode{reduce\_liquidity}). Rather than assuming liquidity is removed from the head of the queue, the engine locates the target order by its identifier. In the unverified specification, an unidentifiable reduction falls back to anonymous volume subtraction (\bcode{(None, \_, \_)}), which decreases cached volume without adjusting an order; because this branch breaks \bcode{ValidBook}, it exists solely as an unverified fallback for depth-limited feeds and is strictly rejected by the guarded total engine.

Targeted reductions leave untargeted price levels intact:

\begin{theorem}[Isolation of Targeted Reduction, \bcode{ValidLevel\_other}]
\label{thm:validlevel_other}
Let $(V, Q)$ be a level at price $P$ that is valid with respect to the order map $\mathcal{M}_{orders}$, and let $id$ be an identifier that does not occur in $Q$. If $\mathcal{M}'_{orders}$ is obtained from $\mathcal{M}_{orders}$ by removing $id$ or reducing its size, then $(V, Q)$ is valid at $P$ with respect to $\mathcal{M}'_{orders}$.
\end{theorem}

Within the target's own queue, the lemma \bcode{filter\_\allowbreak and\_\allowbreak shift\_\allowbreak preserves\_\allowbreak elements} further establishes that when \bcode{filter\_\allowbreak and\_\allowbreak shift} reduces or removes a target within its own queue, untargeted orders retain their identities and relative order, so that no ghost orders are created or lost during targeted matching. Both are described, with the rest of \texttt{ListBook.v} and \texttt{MarketBookProofs.v}, in Supplementary Material Part~II, Appendix~E.

\subsection{Multi-Horizon Depth Scaling and Snapshot Resynchronisation}

Feeds report order book depth at different horizons: LOBSTER files at a stated number of levels, venue depth feeds, and full-depth order-by-order files. In a $K$-level feed, orders beyond the visible window $K\cdot\delta$ are omitted from the event stream; when prices drift by $K$ or more ticks, previously unobserved orders move into the visible window without submission messages, inducing cumulative drift over a session. Shallow feeds cross this boundary more often than deep ones.

A simulator can compensate by periodically replacing its per-level volumes with those of a published snapshot. Where the discrepancy at a level is attributed within the queue is a modelling choice with consequences for simulated fills:
\begin{itemize}
    \item \textbf{Proportional policy:} scale all resting orders at the level by $\alpha = V_{\text{exchange}} / V_{\text{internal}}$, modelling uniform cancellation when specific locations cannot be resolved.
    \item \textbf{Pessimistic policy:} deduct the discrepancy from the tail of the queue, so that orders ahead keep their positions, modelling unobserved cancellations behind visible priority.
    \item \textbf{Optimistic policy:} deduct it from the head, so that orders behind move forward, modelling unobserved aggressive sweeps or hidden fills.
\end{itemize}
Snapshot resynchronisation is not a remedy for engine inaccuracy, which Section~\ref{sec:invariants} rules out, but an external compensation for data horizon and depth truncation. With a full-depth file replayed from the pre-market, as in Section~\ref{sec:fulldepth}, no resynchronisation is needed.\footnote{VMS does not yet implement resynchronisation, and none of the three policies is verified. A specification would state which invariants resynchronisation must preserve, for instance that positions remain the running sum of sizes.}

\subsection{Data Provenance}
\label{sec:provenance}

Attributing a discrepancy to $\mathcal{D}_{\text{market}}$ requires knowing where each event came from and what was done to it. VMS treats provenance in three tiers, distinguished by how much is guaranteed:
\begin{itemize}
  \item \textbf{Proved.} \bcode{Provenance.v} models a lineage chain: a root record (source file, byte offset, raw event code, adapter version) followed by transformation records, each classified as \bcode{Observed}, \bcode{Inferred}, \bcode{Synthesized} or \bcode{Corrected} and carrying a reason. Five theorems, all closed under the global context, establish that the initial chain is valid, that appending preserves validity, that the root is immutable, that existing history is preserved as an exact prefix, and that the chain grows by exactly one record per transformation (Supplementary Material Part~II, Appendix~H). The module is extracted to OCaml alongside the kernel.
  \item \textbf{Enforced by types (Prototype, LOBSTER ingestion).} Every event in the canonical event schema (\texttt{Canonical\_event}) carries a \texttt{provenance} record backed by the extracted \bcode{Provenance.v} lineage chain, together with an independent capability level (L1, L2, L3, trade-only, derived) stating what the source can support; an event cannot be constructed without one. This layer is wired into the OCaml LOBSTER preprocessor (emitting an optional JSONL audit stream alongside the unchanged \texttt{.tvms} binary), whereas the Python CME/Databento converter writes \texttt{.tvms} directly without provenance.
  \item \textbf{Recorded, trusted (Prototype).} Each replay emits a manifest (\texttt{Replay\_manifest}) recording the SHA-256 hash of the input file, the schema version, the engine's git commit, the event count and the timestamp range, and a data-quality report (\texttt{Quality\_report}) auditing sequence gaps, duplicates, timestamp anomalies and unmatched reductions, assigning a quality grade (\bcode{Clean}, \bcode{Degraded}, \bcode{Ineligible}) separate from the feed's capability level.
\end{itemize}
Linking each resting order in the reconstructed book back to the raw messages that caused it is future work (Section~\ref{sec:extensions}). Even without full per-order message linkage, these three provenance tiers complement the verified queue-position deltas of Section~\ref{sec:intro}: in a cancellation-ahead investigation, an investigator can trace the input record through the manifest and lineage log (where emitted) and verify from the specification and delta-soundness theorem (\bcode{reduce\_liquidity\_delta\_sound}) that the reported queue advance matches the model.

\section{Extraction Directives, Multicore Runtime \& Atomic Handoff}
\label{sec:extraction}

High-throughput backtesters must process millions of events per second while evaluating strategy signals. VMS combines an extracted verified core, made fast by targeted extraction directives, with an asynchronous multicore shell in OCaml~5.

\subsection{Multicore Runtime Integration \& Atomic Handoff Mechanics}

The verified core is purely functional and stateless: it maps an incoming event $m$ and current book state $\mathcal{B}$ to an updated book $\mathcal{B}'$ and queue-position delta. In accordance with the Decoupled Dual-Loop architecture (Section~\ref{sec:system_architecture}), the unverified OCaml~5 shell instantiates separate domains (\bcode{Domain.spawn}) for latency-critical tick replay and background analytical estimation.

The inter-domain parameter exchange executes via a zero-allocation three-slot \bcode{Float.Array.t} and \bcode{Atomic.t} mailbox in the public domain runner (\texttt{decoupled\_multicore\_runner.ml}). The slow domain writes an updated parameter vector into the next slot and increments \bcode{corridor\_seq}, while the fast loop samples the latest published slot inline. By default the mailbox follows latest-value semantics: intermediate parameter updates can be overwritten when the analytical loop publishes faster than ticks arrive, and permitted staleness is unbounded. With \texttt{--replay-sync}, the fast loop waits for \bcode{corridor\_seq} to advance after each trigger (rather than comparing timestamps), preventing equal-timestamp triggers from coalescing. Outdated slots are overwritten in place without heap allocation.\footnote{While the inter-domain mailbox avoids lock contention and per-update heap allocation, OCaml~5 minor garbage collections remain stop-the-world across domains~\cite{sivaramakrishnan2020}; allocation in the analytical domain can therefore introduce transient pause times on the tick thread. As a possible extension for workloads requiring OS-level GC isolation, the analytical loop could be hosted in a separate OS process communicating via POSIX shared-memory seqlocks. Operational correctness of the concurrent handoff under the OCaml memory model is an architectural assumption outside the verified kernel's proof boundary.} Independent market feeds can additionally be partitioned across isolated operating system processes (Section~\ref{sec:throughput}).

\subsection{Extraction Directives \& Allocation}

The extraction tax arises during code generation, and this is where VMS removes it. Rocq's default extraction realises numbers as inductive data, price and order maps with the specification library's \bcode{FMapAVL}, comparison results as an inductive type, and list functions as their specification definitions~\cite{letouzey2008}. \bcode{Extraction.v} (in the repository; Supplementary Material Part~II, Appendix~F) applies five groups of directives, each of which buys speed by adding a trusted assumption (Table~\ref{tab:directives}).

\begin{table}[htbp]
\centering\scriptsize
\caption{Extraction directives, their purpose, and what they add to the trusted computing base.}
\label{tab:directives}
\begin{tabularx}{\textwidth}{>{\raggedright\arraybackslash}p{3.4cm} >{\raggedright\arraybackslash}X >{\raggedright\arraybackslash}X}
\toprule
\textbf{Directive} & \textbf{Purpose} & \textbf{Trusted assumption} \\
\midrule
\texttt{ExtrOcaml\allowbreak ZInt}, \texttt{ExtrOcaml\allowbreak NatInt}; \texttt{Z.add}, \texttt{sub}, \texttt{mul}, \texttt{min}, \texttt{max}, \texttt{opp}, \texttt{eqb}, \texttt{leb}, \texttt{ltb} inlined to OCaml operators; \texttt{MachineInt.max\_int}/\texttt{min\_int} $\mapsto$ \texttt{Stdlib.max\_int}/\texttt{min\_int} & Machine integers instead of binary/unary inductive numbers & Boundedness vs.\ extraction: \bcode{OverflowGuard.v} proves that guarded replay preserves \bcode{BoundedBook} within $[\texttt{Stdlib.min\_int}, \texttt{Stdlib.max\_int}]$; the extraction mapping of arithmetic operators, intermediate expressions, and unguarded entry points (\bcode{process\_message\_unchecked}) remain trusted. \\
\texttt{comparison} $\mapsto$ \texttt{int}; \texttt{Z.compare}, \texttt{Pos.compare} inlined & Comparison results as machine integers & The inlined comparisons agree with Rocq's. \\
\texttt{OrderMap}, \texttt{PriceMap}, \allowbreak\texttt{SizeAugmentedQueue.\allowbreak OrderMap} $\mapsto$ OCaml \texttt{Map.Make(Int)} & Native stdlib maps instead of the extracted \texttt{FMapAVL} & OCaml's \texttt{Map.Make(Int)} satisfies the map interface with native integer keys. (Its speedup is conflated with \texttt{List.rev} in commit \texttt{1f00a5b} and has not been isolated independently; see Supplementary Material Part~II, Appendix~I). \\
\texttt{rev}, \texttt{app}, \texttt{map} $\mapsto$ \texttt{List.rev}, \texttt{List.append}, \texttt{List.map} & Linear, tail-recursive list reversal instead of the specification's quadratic, append-based \texttt{rev} & Mapping Rocq's specification \texttt{rev} to OCaml's native \texttt{List.rev} replaces repeated append with standard-library linear list reversal (implemented via \texttt{rev\_append}), adding the equivalence of \texttt{List.rev} to the trusted base. \\
Records inlined to OCaml records; \texttt{tree\_level}, \texttt{tree\_book} and the queue types identified with existing OCaml declarations & Avoid translation wrappers between extracted and shell types & Constructors, field order and field accessors agree. \\
\bottomrule
\end{tabularx}
\end{table}

The largest single effect comes from the list directive: the specification library's \texttt{rev} is defined by repeated append, so reversing a level's queue on every reduction costs time and allocation quadratic in the queue's length, which on a full-depth day with queues of hundreds of orders dominates everything else. The native-map and integer directives remove the remaining representation overhead. Supplementary Material Part~II, Appendix~I measures the effect of each group of directives.

The extracted kernel remains a persistent functional program, so it allocates: every update builds new map and tree nodes, and the old ones become garbage. Section~\ref{sec:alloc} reports the measured allocation per message; it is essentially the same for the extracted engines as for hand-written OCaml of the same design.

\section{Empirical Evaluation \& Benchmark Results}
\label{sec:eval}

We evaluate VMS on full trading days of LOBSTER equity data and one day of CME futures data, on the UCL Computer Science HPC cluster.

\subsection{Experimental Setup \& Dataset Specification}

All measurements were made on the UCL CS HPC cluster (\texttt{wise}). Jobs were submitted via Grid Engine (\texttt{qsub}) with a 16\,GB memory reservation (\texttt{-R y -l tmem=16G -l h\_vmem=16G}) and executed inside Singularity containers (\texttt{docker://ubuntu:22.04}). Single-core measurements ran on node \texttt{saunders-608-22.local} (dual Intel Xeon Gold 5118 @ 2.30\,GHz) and the multi-ticker measurement on \texttt{abner-601-2.local} (dual Intel Xeon E5-2650 v2 @ 2.60\,GHz, 16 cores). The toolchain is Coq~8.19.2 and OCaml~5.2.0 without flambda; binary hashes are recorded in \texttt{data/logs/build\_provenance.txt}. Every number below is regenerated from a committed log under \texttt{data/logs/} by \texttt{paper/tools/gen\_ablation\_table.py} or quoted with its log.

The primary dataset is a full-depth LOBSTER file for AAPL on 2026-08-03, starting at 06:55 from an empty book: 5{,}582{,}652 messages, 182\,MB in binary form, all satisfying \bcode{ValidMessage}. A shallow 20-level AAPL day (492{,}059 messages) is used as a throughput workload, and six further ticker-days as listed in Table~\ref{tab:tree_vs_list}. The like-for-like comparison of Section~\ref{sec:tax} was run as one job: rows 4a--5c were checked for parity, warmed up once and then timed \contempReps{} times each in rotated order, each run in its own process, pinned to core~\contempCore{} of \texttt{\contempHost} (Supplementary Material Part~II, Appendix~G). The external-baseline comparison of Table~\ref{tab:external} is a separate job of the same design that also times hftbacktest and the C++ engine, with inputs copied to node-local disk; it was submitted four times, and the table pools the \extRuns{} runs the scheduler did not suspend (Section~\ref{sec:threats}).

\subsection{Throughput \& Multicore Scalability}
\label{sec:throughput}
\label{sec:fulldepth}

\paragraph{Full-depth replay.} The full guarded simulator replays the full-depth AAPL day in 8.31\,s median wall-clock time (7.45\,s median user CPU over three repetitions), i.e.\ 749{,}852 messages per second of user CPU on one core, ending with 79{,}165 resting orders (log: \texttt{data/logs/qsub\_same\_node\_benchmark.stderr}). The engine loop alone runs at about 1.18 million messages per second unguarded and 920 thousand guarded (Table~\ref{tab:ablation}).

\paragraph{Tree versus list queue across seven days.} Table~\ref{tab:tree_vs_list} compares the unguarded tree-queue and list-queue kernels across seven ticker-days. The tree runs between $0.9\times$ and $1.5\times$ as fast as the list, the advantage growing with book depth: on shallow books short lists are competitive, while on deep books the list's $O(n)$ position shift dominates.

\begin{table}[htbp]
\centering\small
\caption{Kernel-only execution times for the unguarded replay kernels (median user CPU over three repetitions on \texttt{saunders-608-22.local}; \texttt{simulator/bench/bench.exe <file> 3}; log: \texttt{data/logs/qsub\_tree\_vs\_list.stdout}). Speedup is List / Tree.}
\label{tab:tree_vs_list}
\setlength{\tabcolsep}{4pt}\footnotesize
\begin{tabular}{l r r r r}
\toprule
\textbf{Dataset} & \textbf{Messages} & \textbf{Tree Queue} & \textbf{List Queue} & \textbf{Speedup} \\
\midrule
\texttt{data/ORCL/ORCL\_2026-03-02.tvms} & 616{,}351 & 0.361\,s & 0.348\,s & 0.96$\times$ \\
\texttt{data/META/META\_2026-03-02.tvms} & 411{,}917 & 0.241\,s & 0.223\,s & 0.93$\times$ \\
\texttt{data/demo\_output.bin} & 492{,}059 & 0.309\,s & 0.295\,s & 0.95$\times$ \\
\texttt{data/output\_dense.bin} & 5{,}582{,}652 & 4.384\,s & 5.430\,s & 1.24$\times$ \\
\texttt{data/AAPL/AAPL\_2026-03-02.tvms} & 2{,}505{,}787 & 1.962\,s & 2.769\,s & 1.41$\times$ \\
\texttt{data/NVDA/NVDA\_2026-03-02.tvms} & 9{,}078{,}243 & 6.802\,s & 9.725\,s & 1.43$\times$ \\
\texttt{data/GOOG/GOOG\_2026-03-02.tvms} & 3{,}016{,}804 & 2.327\,s & 3.466\,s & 1.49$\times$ \\
\bottomrule
\end{tabular}
\end{table}

\paragraph{Multi-instrument parallel replay throughput.} Replaying five tickers (AAPL, META, ORCL, GOOG, NVDA; 15{,}629{,}102 messages) as five independent backtest processes on cluster node \texttt{abner-601-2.local} (a dual-socket server with two 8-core Intel Xeon E5-2650~v2 processors, 16 physical cores) yielded wall-clock times between 15.44\,s and 24.23\,s across five completed runs (median 20.51\,s, an aggregate 762{,}023 messages per second; log: \texttt{data/logs/qsub\_parallel.stdout}, excluding two early startup aborts of $\sim$1.2\,s). The fastest run completed in 15.44\,s (1{,}012{,}141 msg/s). This is process-partitioned parallel execution across instruments (each running an independent single-threaded backtest process) rather than concurrent multi-threaded processing of a single book. Notice that this multi-instrument benchmark was executed on \texttt{abner-601-2.local} rather than the dual-socket Xeon Gold 5118 node (\texttt{saunders-608-22}) used for the single-instrument ablation runs. Aggregate throughput is heavily constrained by load imbalance across tickers: NVDA alone accounts for 9.08 million of the 15.63 million messages (58.1\%), making it the bottleneck process, along with inter-process startup and binary decoding overheads.

\subsection{Allocation \& GC Telemetry}
\label{sec:alloc}

The engine loop records the words allocated per message and the number of major collections (\bcode{Gc.stat}). On the full-depth day, the extracted tree engine allocates \wordsTreeExtracted{} words per message against \wordsTreeHand{} for the hand-written tree engine, and the extracted list engine \wordsListExtracted{} against \wordsListHand{} for the hand-written list engine: extraction adds 1--2\% to allocation. Every variant performs three major collections over the 5.58-million-message replay. The runtime guard adds allocation as well as time (269.4 words per message guarded against 251.5 unguarded).\footnote{Per-message latency percentiles and pause times have not been measured; the figures here are throughput and allocation only.}

\subsection{Extraction Tax}
\label{sec:tax}

We measure the tax against \emph{correct unverified code in the same language, with the same algorithm and data structures}, because only that comparison isolates what verification costs. Table~\ref{tab:ablation} compares the verified engines with three hand-written OCaml engines on the full-depth day. Before timing, every engine was checked against the verified list engine (row 4c): all end with identical books---\ablationOrders{} resting orders, every level and volume, every order's queue position---and emit identical delta streams (hash \texttt{\contempDeltaHash}). The hand-written engines are therefore \emph{correct} engines, not simplified ones.

\begin{table}[htbp]
\centering
\caption{The verified engines (rows 4a--4c) against correct hand-written OCaml engines (rows 5a--5c) on the full-depth AAPL day (5{,}582{,}652 messages). Median and inter-quartile range of the engine loop's user CPU time over \contempReps{} rotated runs in one job on \texttt{\contempHost}; ``vs 5b'' is the ratio to the fastest hand-written list engine. ``pass'': same final book, queue positions and delta stream as row 4c.}
\label{tab:ablation}
\resizebox{\textwidth}{!}{\ablationcoretable}
\end{table}

The measurements separate three costs under a three-tier taxonomy:
\begin{enumerate}
  \item \textbf{The extraction tax (code generation overhead).} Row 5c is written to the verified tree engine's design---the same persistent AVL tree keyed by arrival sequence, the same node fields, the same rebalancing rule, the same identifier map and the same event handling---so rows 4a and 5c differ only in being extracted or hand-written. The extracted tree engine takes \taxTreeExtraction$\times$ the CPU time of row 5c on the full-depth day and \demoTaxTreeExtraction$\times$ on the shallow day, between \pairTreeLo{} and \pairTreeHi{} in each of the \contempReps{} paired repetitions: there is no measurable extraction tax on the tree.\footnote{The 2--3\% difference in favour of the extracted engine is within run-to-run variation and should not be read as extracted code being faster.} Row 5a likewise copies the verified list engine's design; the extracted list engine takes \taxExtraction$\times$ its CPU time on the full-depth day (between \pairListLo{} and \pairListHi{} in every repetition) and \demoTaxExtraction$\times$ on the shallow day.
  \item \textbf{The guard tax (input validation overhead).} The verified runtime guard (row 4b against 4a) adds \guardOverheadPct\% on the full-depth day and \demoGuardOverheadPct\% on the shallow day, mostly by repeating the order, level and queue lookups that the transition then performs. The guard is what makes the engine robust to malformed inputs, and any engine that must survive malformed feeds needs an equivalent check; the verified engine's is proved sufficient. Where a feed is known to satisfy \bcode{ValidMessage}, as the extracted decider establishes for the full-depth day, the theorems cover the unguarded run and the guard can be omitted.
  \item \textbf{A data-structure effect (algorithmic improvement).} The extracted tree engine runs in \taxTreeUnguarded$\times$ the CPU time of the fastest hand-written list engine (row 5b), \treeFasterPct\% faster, on the full-depth day, and in \demoTaxTreeUnguarded$\times$ on the shallow day, where queues are short and lists are competitive. This is an algorithmic improvement arising from data structure choice ($O(\log n)$ tree vs $O(n)$ list queue), not a negative verification tax: the hand-written tree engine achieves identical throughput (\medTreeHand\,s against \medTreeUnguarded\,s). What formal verification contributes is the refinement proof establishing that the complex size-augmented tree is semantically equivalent to the list specification along entire traces, making the faster data structure safe to deploy without risk of queue priority corruption.
\end{enumerate}

\paragraph{External baselines.} Two unverified engines that reconstruct the same book from the same feed place VMS relative to general-purpose code. hftbacktest~\cite{hftbacktest} is an open-source backtester with a Rust core whose Level-3 mode keeps a first-in-first-out queue of every resting order at each price level; the C++20 reference engine (\texttt{tools/cpp\_baseline}) keeps \texttt{std::map} price levels, a \texttt{std::vector} queue per level and an \texttt{std::unordered\_map} order index. Both preserve the order of each queue but compute no queue positions, whereas VMS emits a position delta for every order behind each reduction; computing and shifting queue positions accounts for significant work per message, so the external baseline comparison illustrates the runtime gap between persistent, garbage-collected functional data structures and in-place mutable memory rather than an extraction cost. All engines were timed in one job per run, with input loading outside every timer, and both external engines end the day with the same \extLevels{} price levels and volumes as row~4a (Table~\ref{tab:external}). hftbacktest takes \extHbtShare$\times$ and the C++ engine \extCppShare$\times$ the CPU time of the extracted tree engine. The hand-written tree engine (row~5c) is no closer to either, so the gap lies between persistent, garbage-collected OCaml structures and in-place mutation, not between verified and unverified code; closing it is a question for verified imperative code (Section~\ref{sec:extensions}).\footnote{An earlier measurement of the C++ engine reported 1.511\,s user CPU for the whole process, including decoding (log: \texttt{data/logs/qsub\_same\_node\_benchmark.stderr}), and a later job timed 4.93\,s on this node with the input read from network storage inside the timed loop (log: \texttt{data/logs/qsub\_cpp\_baseline.stdout}); with the input loaded first it takes \extCppMed\,s.}

\begin{table}[htbp]
\centering
\caption{Verified and hand-written OCaml engines against two unverified external engines on the full-depth AAPL day. Median and inter-quartile range of user CPU time over \extReps{} rotated repetitions (\extRuns{} jobs of five) on core~\extCore{} of \texttt{\extHost}; ratios are formed within this measurement. ``Positions'': whether the engine computes queue positions. ``pass'': same final book, queue positions and delta stream as row~4c; ``levels'': same price levels and volumes as row~4a. Logs: \texttt{data/logs/qsub\_engine\_comparison\_run\{1,4\}.stdout}.}
\label{tab:external}
\resizebox{\textwidth}{!}{\externaltable}
\end{table}

\subsection{Parity \& Correctness Testing}

Three independent checks confirm that the extracted engine computes what the specification says.
\begin{itemize}
  \item \textbf{Bit-for-bit parity.} All six engines of Table~\ref{tab:ablation} end the full-depth day with identical books, queue positions and delta streams (Section~\ref{sec:tax}).
  \item \textbf{Differential testing.} The test suite replays 2{,}500 random events (1{,}229 submits, 496 partial cancels, 527 visible executions and 248 deletes) through the extracted kernel and an independent hand-written reference engine, comparing after every event every price level and its volume, the queue position of every resting order (719{,}444 position comparisons in total) and the returned delta. All comparisons agree.
  \item \textbf{End-of-day agreement.} Replaying the full-depth AAPL day through the extracted kernel and the reference engine (\texttt{bench.exe data/output\_dense.bin 1 ref}) gives the same price levels and aggregate volumes at the end of the day.
\end{itemize}

\section{Discussion \& Future Directions}
\label{sec:discussion}

The construction of VMS offers broader lessons for verified system design and financial engineering.

\subsection{Verification-Guided Financial Software}

Formal verification has long been considered incompatible with high-throughput systems because of the overhead of extracted functional representations. VMS shows that, for this workload, the extraction tax is not intrinsic to verification. It arises where extracted code inherits the specification library's representations and asymptotics, and targeted extraction directives remove it: with the same algorithm and data structures, the extracted tree engine is as fast as hand-written OCaml. Proof also shapes which data structures can safely be used. The refinement theorem made a size-augmented tree queue safe to adopt, and on deep books that tree is what makes the verified engine faster than every correct hand-written list engine. The lesson for other verified systems is to measure the extraction tax against correct unverified code in the same language, separating data structure algorithmic effects from code-generation overhead and runtime platform choices.

The verified guard has a second use. As automated strategies, including reinforcement-learning and LLM-based agents, are connected to market infrastructure, a proved check of message validity in front of the book is a natural boundary: whatever an upstream component sends, the book's invariants hold.

\paragraph{LLM-assisted proof engineering and maintenance.} As detailed in Section~\ref{sec:related}, the proofs, engines, and test harnesses of VMS were constructed with LLM assistance. In practice, the primary software engineering challenge was not proof synthesis but proof maintenance across iterations: regenerating proofs as specification definitions and invariants evolved. Because acceptance is strictly mechanical (\texttt{coqchk} rejecting unproven axioms and continuous integration failing on admitted lemmas), proof maintenance reduces to an automated regression check. Automated assistance transforms the economics of formal verification, shifting human effort from interactive tactic search to defining accurate specifications, scoping the trusted computing base, and auditing input preconditions.

\subsection{Extensions \& Infrastructure Frameworks}
\label{sec:extensions}

\subsubsection{Advanced Applications \& Future Work}
\begin{enumerate}
    \item \textbf{Verified imperative code:} the remaining gap to C++ is a language and data-structure gap. Verified C (via CertiCoq~\cite{certicoq2017}) or verified Rust (via Aeneas~\cite{aeneas2022} or Creusot~\cite{denis2022}) would let the same specification drive an in-place engine.
    \item \textbf{A fused guard:} merging the validity check into the transition's own lookups, with a proof that the fused step equals check-then-apply, would recover most of the guard tax.
    \item \textbf{Exact queue tracking for simulated orders:} proving that the tracked position of each strategy order equals the volume of surviving orders ahead of it (Supplementary Material Part~II, Appendix~E.6).
    \item \textbf{Provenance linked to book state:} threading a lineage identifier through the book, so that each resting order maps back to its source file and byte offset, and proving that every \bcode{Inferred} or \bcode{Synthesized} record carries a reason.
    \item \textbf{A matching engine under full information:} specifying matching under $\mathcal{I}_{\text{exchange}}$ and proving the absence of crossed books and price--time priority there (cf.~\cite{garg2024}).
    \item \textbf{Level-2 feeds and snapshot resynchronisation,} with a specification of what resynchronisation may change.
    \item \textbf{Machine-integer intermediate-expression and extraction bounds:} \bcode{OverflowGuard.v} and \bcode{MachineInt.v} now prove that guarded replay preserves \bcode{BoundedBook} (keeping book quantities in $[\texttt{Stdlib.min\_int}, \texttt{Stdlib.max\_int}]$) and boundary tests exercise overflow rejection; mechanically verifying intermediate arithmetic expressions and the OCaml extraction semantics remains future work.
    \item \textbf{Verified concurrency:} formalising the atomic-cell handoff, and lock-free ring buffers, in a weak-memory program logic (Supplementary Material Part~I (Appendix~C)).
    \item \textbf{Richer strategy layers:} Hamilton--Jacobi--Bellman market-making with inventory penalties, and Hawkes intensity estimators for order-flow clustering~\cite{bacry2015}, in the cold path.
\end{enumerate}

\subsubsection{Open-Source Research Infrastructure Frameworks}

To support reproducible academic research and backtesting, VMS adopts an architectural roadmap that positions the verified limit order book engine as one high-assurance replay backend consuming a shared canonical event model. Under this multi-phase framework, venue-specific ingestion adapters parse raw exchange feeds into normalized canonical events with provenance metadata, which can be dispatched either to an unverified reference engine or to the verified kernel for the supported order types, with explicit fallback handling for unmodelled venue semantics. The current modules establish Phase-1 prototype contracts defining these interfaces:
\begin{enumerate}
    \item \textbf{Versioned canonical event schema (\bcode{Canonical\_event}):} a Phase-1 event structure wired into LOBSTER ingestion (with optional JSONL audit emission; not yet wired into the Python CME converter), carrying dual timestamps, a capability matrix separated from quality metrics, and provenance backed by the extracted \bcode{Provenance.v} lineage module.
    \item \textbf{Data quality reports (\bcode{Quality\_report}):} auditing sequence gaps, duplicates, timestamp anomalies and unmatched reductions to assign data-hygiene grades (\bcode{Clean}, \bcode{Degraded}, \bcode{Ineligible}) independently of feed capability levels.
    \item \textbf{Lineage and provenance (\bcode{Provenance}):} mechanised in Rocq and extracted to OCaml, with proofs of root immutability (\bcode{lineage\_root\_immutable}) and append-only history (\bcode{prefix\_history\_preserved}).
    \item \textbf{Deterministic replay manifests (\bcode{Replay\_manifest}):} dataset SHA-256 hashes, schema version, engine commit, event counts and timestamp ranges for every run.
    \item \textbf{Proof-coverage manifests:} \texttt{scripts/generate\_tcb\_report.py} writes a machine-readable map from proved theorems to extracted modules (\bcode{data/tcb\_coverage\_report.json}).
    \item \textbf{Proof-checker build artefacts:} continuous integration runs \texttt{coqchk} on every commit (\texttt{scripts/run\_proof\_checker.sh}) and fails unless it reports no axioms; a Nix flake pins the toolchain.
\end{enumerate}

\subsection{Threats to Validity}
\label{sec:threats}

\paragraph{Evaluation.} The tree comparison rests on one hand-written engine written to the verified design; a differently designed or more aggressively tuned hand-written tree could be faster, so row 5c bounds the extraction tax for this design rather than for tree engines in general. Core pinning restricted each run to one core, but the job did not reserve the node exclusively. On the shallow day the engines handle its invalid messages differently and so do not do identical work. The binary for rows 4a--5c was built before its recorded commit \texttt{\contempCommit}; the only source change in that commit is to a parity-reporting path the timed runs do not execute. The external engines of Table~\ref{tab:external} compute no queue positions and so do less work per message than VMS, and hftbacktest's replay is driven from Python through numba. Of four submissions of that job, one was killed and one ran 6--14\% slower after the scheduler suspended it; the table pools the two that were not suspended. The full-depth evidence rests on one equity day and one futures day.

\paragraph{Proofs.} The specification is that of a replay kernel; its invariants are necessary but not sufficient for agreement with the exchange. Every core theorem assumes \bcode{ValidMessage} and says nothing about an unguarded run after its first violation; the guarded engine lifts this restriction. The converters that map venue records onto engine events are not verified; for the futures converter the evidence is the validity audit and agreement between the converter's and the engine's final resting-order counts on one day.

\section{Conclusion}

This paper introduced the Verified Market Simulator (VMS), a formally verified limit order book reconstruction kernel and backtesting platform. Developed in Rocq and extracted to native OCaml~5, VMS bridges formal verification and high-throughput financial engineering. We established the top-level preservation theorem (\bcode{process\_message\_valid}), a two-tier size-augmented tree refinement lifted to whole traces with identical queue-position deltas, a guarded total engine, and time priority inside price levels, all axiom-free; and we handled empirical feed anomalies through Order-ID targeted matching and an extracted validity audit of real feeds.

With the same algorithm and data structures, extraction costs nothing measurable on the tree engine (\taxTreeExtraction$\times$) and \listTaxLoPct--\listTaxHiPct\% on the list engine, and the verified guard that makes the engine total adds \guardOverheadPct\%. Because proof makes the size-augmented tree safe to use, the verified engine runs in \taxTreeUnguarded$\times$ the CPU time of the best correct hand-written list engine on deep books, and the guarded simulator replays a full AAPL day at about 750 thousand messages per second on one core. Formal verification can be deployed in performance-sensitive financial software without paying a verification tax.

\paragraph{Artifact and provenance of this paper.} Rocq sources, extraction, OCaml shell, tests and scripts: \url{https://github.com/firoozye/verified_market_simulator}. Every Rocq listing in this paper is generated by \texttt{paper/tools/gen\_listings.py} from commit \codecommit{} of that repository, and Supplementary Material Part~II, Appendix~F maps each to its file and line; every reported measurement names the committed log it comes from. All proofs are checked axiom-free by \texttt{coqchk} (\texttt{bash scripts/run\_proof\_checker.sh}), which also runs in continuous integration. \emph{[Archival DOI to be assigned upon publication.]}

\section*{Acknowledgements}

N.~Firoozye thanks Fauziah Ariff for her insightful comments throughout the project, and Prof.\ Tomaso Aste for encouraging this line of work. A.~Litchev acknowledges the support of UCL's EPSRC Landscape Award (UELA). The authors thank Gabriel Borrageiro for his constructive feedback and technical insights, which helped sharpen the academic narrative, the treatment of data provenance and shaped the infrastructure roadmap. The authors used Google Gemini and Anthropic Claude for code translation and generation, proof development, review and manuscript drafting and revision; all claims were checked against the artifact by the authors.

\end{document}


\maketitle

\appendix
\setcounter{section}{4}

\section{Proof Architecture}
\label{app:model}
\label{app:proofs}
\label{app:refinement}

This appendix is a map of the Rocq development in \texttt{simulator/proofs/} of the repository, at commit \codecommit{}. It says what each file defines and proves and names its principal results, so that a reader can go from a claim in the paper to the file and theorem that establishes it. The definitions quoted in the main text (Sections~4--5) are generated from these files; Appendix~\ref{app:trace} gives their file and line.

\subsection{How the files fit together}

Figure~\ref{fig:modules} shows the module structure. The list specification (\texttt{ListBook.v} and its invariant proofs \texttt{MarketBookProofs.v}, re-exported by the \texttt{MarketBook.v} facade) and the size-augmented tree queue (\texttt{SizeAugmentedQueue.v}) are developed separately and related by \texttt{SizeAugmentedQueueInvariants.v} and \texttt{SizeAugmentedQueueFIFO.v} (re-exported by \texttt{SizeAugmentedQueueProofs.v}). \texttt{TreeBook.v} imports \texttt{ListBook.v} directly so edits to list proofs do not rebuild the extraction path, and \texttt{TreeRefinement.v} proves that it refines the list specification. \texttt{MachineInt.v} and \texttt{OverflowGuard.v} establish host-width \bcode{BoundedBook} preservation for \texttt{TotalEngine.v}. The remaining files prove further properties of the tree engine---totality, guarded snapshot initialization, time priority, delta soundness, decidability of the precondition---or stand alongside it (simulated-order fills, provenance).

\begin{figure}[htbp]
\centering
\begin{tikzpicture}[node distance=0.55cm and 0.45cm, m/.style={draw, rounded corners=2pt, font=\scriptsize\ttfamily, fill=blue!6, minimum height=0.52cm, inner sep=3pt}, s/.style={draw, rounded corners=2pt, font=\scriptsize\ttfamily, fill=gray!8, minimum height=0.52cm, inner sep=3pt}, arr/.style={->, >=stealth}]
  \node[m] (models) {Models.v};
  \node[m, below left=0.6cm and 1.1cm of models] (lb) {ListBook.v};
  \node[m, below=0.55cm of lb] (mbp) {MarketBookProofs.v};
  \node[m, below right=0.6cm and 1.1cm of models] (saq) {SizeAugmentedQueue.v};
  \node[m, below=0.55cm of saq] (saqi) {SizeAugmentedQueueInvariants.v};
  \node[m, below=0.55cm of saqi] (saqf) {SizeAugmentedQueueFIFO.v};
  \node[m, below=2.3cm of models] (tb) {TreeBook.v};
  \node[m, above=0.55cm of tb] (mi) {MachineInt.v};
  \node[m, below=0.55cm of tb] (tr) {TreeRefinement.v};
  \node[m, below=0.65cm of tr] (tp) {TimePriority.v};
  \node[m, left=0.45cm of tp] (te) {TotalEngine.v};
  \node[m, right=0.45cm of tp] (vmd) {ValidMessageDecider.v};
  \node[m, left=0.45cm of te] (og) {OverflowGuard.v};
  \node[m, left=0.45cm of lb] (ds) {DeltaSoundness.v};
  \node[m, right=0.45cm of vmd] (us) {UniqueSide.v};
  \node[s, below=0.55cm of ds] (algo) {AlgoBook.v};
  \node[s, above=0.55cm of ds] (prov) {Provenance.v};
  \node[s, below=0.55cm of og] (cx) {Counterexamples};
  \draw[arr] (models) -- (lb); \draw[arr] (models) -- (saq);
  \draw[arr] (lb) -- (mbp);
  \draw[arr] (saq) -- (saqi); \draw[arr] (saqi) -- (saqf);
  \draw[arr] (lb) -- (saqf); \draw[arr] (mbp) -- (tr);
  \draw[arr] (lb) -- (tb); \draw[arr] (saq) -- (tb); \draw[arr] (mi) -- (tb);
  \draw[arr] (tb) -- (tr); \draw[arr] (saqf) -- (tr);
  \draw[arr] (tr) -- (te); \draw[arr] (tr) -- (tp); \draw[arr] (tr) -- (vmd);
  \draw[arr] (mi) -- (og); \draw[arr] (tr) -- (og); \draw[arr] (og) -- (te);
  \draw[arr] (lb) -- (ds); \draw[arr] (lb) -- (us); \draw[arr] (us) -- (vmd);
  \draw[arr] (lb) -- (algo);
\end{tikzpicture}
\caption{Module structure of the Rocq development. An arrow means ``is used by''. Blue: the kernel and its refinement; grey: modules alongside it. \texttt{Extraction.v} extracts \texttt{TreeBook}, the decider, the guarded engine, \texttt{AlgoBook} and \texttt{Provenance}.}
\label{fig:modules}
\end{figure}

\subsection{The list specification: \texttt{Models.v}, \texttt{ListBook.v}, and \texttt{MarketBookProofs.v}}

\texttt{Models.v} defines the vocabulary shared by every other file: orders (identifier, size, price), sides, the seven LOBSTER event types and messages, and the position delta that each step returns. \texttt{ListBook.v} defines the executable list specification: the book of Section~4.1, the queue operations (\bcode{enqueue}, \bcode{filter\_and\_shift}, \bcode{cancel\_queue}), and the transition \bcode{process\_message}, while \texttt{MarketBookProofs.v} proves the invariants \bcode{ValidQueue}, \bcode{ValidLevel} and \bcode{ValidBook}, and the precondition \bcode{ValidMessage} (with \texttt{MarketBook.v} serving as a compatibility facade). For an unknown target (outside \bcode{ValidMessage}) a reduction only lowers the level's aggregate volume, clamped at zero; because this anonymous volume reduction branch (\bcode{(None, \_, \_)}) leaves queued orders unchanged while decrementing volume, it violates \bcode{ValidBook}. It exists solely as an unverified fallback for depth-limited feeds, and the guarded total engine strictly rejects it.

Its principal results, and the dependency structure of the top-level theorem (Figure~\ref{fig:mb_deps}):
\begin{itemize}
  \item \bcode{process\_message\_valid}: every message satisfying \bcode{ValidMessage} preserves \bcode{ValidBook} (Theorem~5.1); the base case is \bcode{empty\_book\_valid}.
  \item \bcode{process\_initial\_order\_valid}: a submission of a fresh order preserves validity.
  \item \bcode{reduce\_liquidity\_valid}: cancellations, deletions and visible executions preserve validity; it rests on \bcode{apply\_queue\_reduction\_valid} (the reduced level stays valid) and \bcode{ValidLevel\_other} (levels not containing the target stay valid after the order map changes; Theorem~6.1).
  \item \bcode{filter\_and\_shift\_equiv}: the queue walk computes exactly the specified shift; \bcode{filter\_and\_shift\_preserves\_elements}: untargeted orders survive with their identities and relative order.
\end{itemize}

\begin{figure}[htbp]
\centering\small
\begin{tikzpicture}[node distance=0.55cm and 0.35cm, n/.style={draw, rounded corners=2pt, font=\scriptsize\ttfamily, fill=gray!8}]
  \node[n] (top) {process\_message\_valid};
  \node[n, below left=of top] (sub) {process\_initial\_order\_valid};
  \node[n, below right=of top] (red) {reduce\_liquidity\_valid};
  \node[n, below left=of red, xshift=0.6cm] (aq) {apply\_queue\_reduction\_valid};
  \node[n, below right=of red] (other) {ValidLevel\_other};
  \node[n, below=of aq] (fs) {filter\_and\_shift\_equiv / \_preserves\_elements};
  \draw[->] (top) -- (sub); \draw[->] (top) -- (red); \draw[->] (red) -- (aq); \draw[->] (red) -- (other); \draw[->] (aq) -- (fs);
\end{tikzpicture}
\caption{Dependency structure of the top-level theorem \bcode{process\_message\_valid} in \texttt{MarketBookProofs.v}. An arrow points from a result to a lemma it uses.}
\label{fig:mb_deps}
\end{figure}

\subsection{The tree queue: \texttt{SizeAugmentedQueue.v}, \texttt{SizeAugmentedQueueInvariants.v}, and \texttt{SizeAugmentedQueueFIFO.v}}

\texttt{SizeAugmentedQueue.v} defines the AVL tree keyed by arrival sequence, with node size and subtree volume (Section~4): insertion with rebalancing (\bcode{balance}), \bcode{delete\_tree}, \bcode{update\_size\_tree}, position lookup by subtree volumes, the identifier-to-sequence map, and the queue operations \bcode{enqueue}, \bcode{cancel} and \bcode{get\_position}. Separate lemmas, \bcode{enqueue\_valid\_heights} and \bcode{cancel\_valid\_heights}, prove that enqueue and cancel preserve the cached-height invariant \bcode{valid\_heights} when it holds on input. Preservation of the AVL balance condition and logarithmic height bounds remain future work. The abstraction $\pi$ is \bcode{queue\_rev\_list}, an in-order traversal that threads the running position (\bcode{queue\_rev\_list\_go}) and returns the list in reverse arrival order, matching the specification's \bcode{queue\_rev}.

\texttt{SizeAugmentedQueueInvariants.v} and \texttt{SizeAugmentedQueueFIFO.v} (re-exported by the \texttt{SizeAugmentedQueueProofs.v} facade) establish the tree invariant \bcode{ValidQueue} (binary-search order on sequence numbers, consistent subtree volumes, sequence numbers below \bcode{next\_seq}, an identifier map that agrees exactly with the tree) and prove:
\begin{itemize}
  \item \bcode{tree\_enqueue\_equiv}, \bcode{tree\_cancel\_equiv}: the two homomorphisms of Theorem~4.1; \bcode{empty\_queue\_valid}, \bcode{enqueue\_valid}, \bcode{cancel\_valid}: the tree invariant is established and preserved.
  \item The flattening lemmas behind them: \bcode{go\_flat} (the traversal equals positions computed along the in-order flattening), \bcode{flat\_balance} (rebalancing preserves the flattening), \bcode{flat\_update}, \bcode{flat\_delete}, \bcode{flat\_remove\_min} (updates and deletions change exactly the target triple), \bcode{flat\_decompose} (under uniqueness, the target splits the flattening into a prefix and a suffix not containing it).
  \item \bcode{queue\_rev\_list\_go\_update\_size}, \bcode{queue\_rev\_list\_go\_delete}: the two lemmas connecting the traversal to the list specification, under uniqueness of the identifier and, for deletion, equality of the node's size and the removed quantity.
\end{itemize}

\paragraph{Necessity of the size proviso.} The cancellation homomorphism requires that a full removal remove exactly the resting size. Without that proviso it is false: for the queue $[7{:}5;\ 8{:}2]$ (identifier:size), a full removal of order~7 with quantity~3 yields positions $[(8,0)]$ in the tree, which deletes the whole node, but $[(8,2)]$ in the list specification, which shifts later orders by the stated quantity. \texttt{TreeCancelCounterexample.v} builds this queue by two enqueues, proves it satisfies the tree invariant, and proves \bcode{tree\_cancel\_equiv\_needs\_size\_hypothesis}, the negation of the unconditional statement. Likewise \texttt{DeltaSoundCounterexample.v} proves \bcode{delta\_sound\_needs\_resolved\_target}: delta soundness must be stated over the \emph{resolved} target, because an unknown identifier falls back to the anonymous identifier $-p$ and the engine then removes the resting order's whole size.

\subsection{Engine and refinement: \texttt{TreeBook.v}, \texttt{TreeRefinement.v}}

\texttt{TreeBook.v} defines the tree book (\bcode{tree\_level}, \bcode{tree\_book}) and the transition \bcode{tree\_process\_message}, which mirrors \bcode{process\_message} definition for definition with the list queue replaced by the tree queue and the per-side update of a reduction factored into \bcode{tree\_update\_side}. This is the function that is extracted and run.

\texttt{TreeRefinement.v} relates the two engines through \bcode{abs\_book}, \bcode{ValidTreeBook}, \bcode{book\_equiv} and \bcode{ValidTrace} (Section~4). The proof has three layers (Figure~\ref{fig:layers}): at queue level, the homomorphisms and preservation lemmas above; at level level, the size proviso is discharged from the invariant, since \bcode{ValidBook} of the abstracted book fixes every queued order's position as the sum of the order-map sizes ahead of it and the cached volume equals the tree's total size, so every node's size equals its order's size; at book level, the two engines perform the same map operations on corresponding levels, and the price-map functions commute up to extensional equality. Chaining steps along a trace uses that the list engine cannot distinguish \bcode{book\_equiv} books. Its theorems:
\begin{itemize}
  \item \bcode{tree\_process\_message\_refines}: one tree step, abstracted, is \bcode{book\_equiv} to one list step and returns the same delta.
  \item \bcode{tree\_process\_message\_valid}: \bcode{ValidTreeBook} is preserved by every step.
  \item \bcode{tree\_run\_from\_empty\_refines}, \bcode{tree\_run\_from\_empty\_valid}: along every valid trace from the empty book, the engines end in \bcode{book\_equiv} books with identical delta sequences, and the tree book stays valid (Theorem~4.2).
  \item \bcode{tree\_process\_message\_delta\_sound}, \bcode{tree\_get\_next\_queue\_position\_refines},\\
  \bcode{tree\_get\_top\_n\_levels\_refines}: delta soundness and the two query functions used by the shell carry over to the tree engine.
\end{itemize}

\begin{figure}[htbp]
\centering
\begin{tikzpicture}[node distance=0.45cm, l/.style={draw, rounded corners=2pt, font=\scriptsize, fill=blue!6, text width=10.5cm, align=left, inner sep=4pt}, arr/.style={->, >=stealth, thick}]
  \node[l] (q) {\textbf{Queue level} (\texttt{SizeAugmentedQueueInvariants.v}, \texttt{SizeAugmentedQueueFIFO.v}): \bcode{tree\_enqueue\_equiv}, \bcode{tree\_cancel\_equiv} (with the size proviso); \bcode{enqueue\_valid}, \bcode{cancel\_valid}.};
  \node[l, below=of q] (lv) {\textbf{Level level} (\texttt{TreeRefinement.v}): the size proviso is discharged from \bcode{ValidTreeBook}; a reduced level abstracts to the list-reduced level.};
  \node[l, below=of lv] (bk) {\textbf{Book level}: corresponding map operations on corresponding levels; \bcode{tree\_process\_message\_refines}, \bcode{tree\_process\_message\_valid}.};
  \node[l, below=of bk] (tc) {\textbf{Trace level}: steps chained up to \bcode{book\_equiv}; \bcode{tree\_run\_from\_empty\_refines}, \bcode{tree\_run\_from\_empty\_valid}.};
  \draw[arr] (q) -- (lv); \draw[arr] (lv) -- (bk); \draw[arr] (bk) -- (tc);
\end{tikzpicture}
\caption{The three layers of the refinement proof, lifted to whole traces.}
\label{fig:layers}
\end{figure}

\subsection{Further properties of the tree engine}

\begin{itemize}
  \item \texttt{DeltaSoundness.v}: \bcode{reduce\_liquidity\_delta\_sound}, \bcode{process\_message\_reduction\_delta\_sound}: for a valid reduction whose target resolves to an order and a quantity, the returned delta removes exactly that quantity, reports the target's own queue position, and carries its price and the message side.
  \item \texttt{UniqueSide.v}: \bcode{empty\_unique\_side}, \bcode{process\_message\_unique\_side}: no order identifier is queued on both sides of the book; this is what lets the decider check only the message's side.
  \item \texttt{ValidMessageDecider.v}: \bcode{tree\_check\_valid\_message\_correct}: the extracted Boolean check decides \bcode{ValidMessage} on any \bcode{ValidTreeBook}; \bcode{tree\_check\_cheap\_correct}: the cheaper check used by the guard, which inspects only the message's side, also decides \bcode{ValidMessage}, on any valid tree book in which no identifier is queued on both sides (\bcode{SafeTreeBook}).
  \item \texttt{TotalEngine.v}: the guarded engine \bcode{tree\_safe\_process\_message}, which drops invalid messages as explicit no-ops. \bcode{tree\_safe\_step\_valid}, \bcode{tree\_safe\_run\_valid}, \bcode{tree\_safe\_run\_from\_empty\_valid}: validity is preserved on arbitrary input from any safe book; \bcode{tree\_safe\_run\_is\_run\_of\_accepted}: the guarded run equals the core run on the accepted messages. The \bcode{tree\_guarded\_\ldots} variants prove the same for the guard built on the full decider.
  \item \texttt{TimePriority.v}: \bcode{enqueue\_ids} (new orders join strictly at the back), \bcode{cancel\_queue\_ids} (reductions remove only the target and keep the survivors' order), and \bcode{process\_message\_time\_priority}, \bcode{tree\_process\_message\_time\_priority} for whole steps of the list and tree engines.
\end{itemize}

\subsection{Simulated strategy orders: \texttt{AlgoBook.v}}
\label{app:algo}

A backtest inserts simulated (``ghost'') strategy orders into the replayed book. They never enter the exchange's queue; each tracks an estimated queue position that the kernel's deltas advance, and an execution at its level is allocated to it when the executed range reaches it. \texttt{AlgoBook.v} specifies this and is extracted for use by the shell's execution book: \bcode{canonical\_apply\_delta} applies one kernel delta to a strategy order, and \bcode{match\_execution\_level} allocates one execution across the strategy orders at a level in sequence order. It proves \bcode{canonical\_apply\_delta\_pos\_monotone} and \bcode{fold\_canonical\_apply\_delta\_monotone} (deltas from reductions never increase a tracked position) and \bcode{level\_fill\_soundness} (allocating an execution conserves volume---total fills are bounded by the executed quantity---never increases a position, never overfills an order, and fills an order only if it is on the delta's side and price and lies within the executed range). That a tracked position equals the exact volume of the surviving orders that arrived before it is stated as a target (\bcode{prefix\_volume}, \bcode{filter\_survivors}) and not yet proved.

\subsection{Size of the development and the axiom check}

Table~\ref{tab:proofstats} gives the size of each file, counting top-level \texttt{Definition}, \texttt{Fixpoint}, \texttt{Record} and \texttt{Inductive} commands and \texttt{Lemma}, \texttt{Theorem} and \texttt{Corollary} commands.

\begin{table}[htbp]
\centering\small
\caption{Size of the Rocq development, by file (computed from the sources by \texttt{gen\_listings.py}).}
\label{tab:proofstats}
\proofstatstable
\end{table}

\texttt{Assumptions.v} runs \texttt{Print Assumptions} on each of the principal theorems named in this appendix; every one is \emph{closed under the global context}. \texttt{coqchk -o} over all modules (Coq~8.19.2) then reports:
\begin{Verbatim}[fontsize=\scriptsize, frame=single]
CONTEXT SUMMARY
===============
* Theory: Set is predicative
* Axioms: <none>
* Constants/Inductives relying on type-in-type: <none>
* Constants/Inductives relying on unsafe (co)fixpoints: <none>
* Inductives whose positivity is assumed: <none>
\end{Verbatim}
\texttt{scripts/run\_proof\_checker.sh} runs this check in continuous integration and fails unless the axiom line reads \texttt{<none>}, so an admitted lemma cannot enter the development unnoticed.

\section{Extraction and Traceability}
\label{app:extraction}
\label{app:trace}

\texttt{Extraction.v} (112 lines in the repository) applies the five groups of directives of Table~3 and extracts \texttt{TreeBook}, the decider, the guarded engine, \texttt{AlgoBook} and \texttt{Provenance} to OCaml. The main extracted functions are located as follows in the files produced by \texttt{dune build} at commit \codecommit{}:
\begin{center}\scriptsize\extractedtable\end{center}
The definitions and theorems quoted in the main text are generated from the sources; their files and lines are:
\begin{center}\scriptsize\snippettablea\end{center}
\begin{center}\scriptsize\snippettableb\end{center}

\section{Benchmark Protocol}
\label{app:bench}
This appendix records the protocol that benchmark evaluations follow. The measurements of Table~5 and Appendix~\ref{app:history} follow it: one warm-up and \contempReps{} timed runs per variant in separate processes in rotated order, pinning to one core, median and inter-quartile range, and parity checks against the verified list engine; historical builds come from tagged commits. Deviations are listed under Threats (Section~9.3). The other cluster measurements (\texttt{saunders-608-22.local} for single-core, C++ and tree-versus-list runs; \texttt{abner-601-2.local} for parallel execution) used three-run medians without pinning. All used a 16\,GB memory reservation in a Singularity container, with logs committed under \texttt{data/logs/}.
\begin{enumerate}
  \item \textbf{Builds.} Tag one commit per ablation row; build with \texttt{dune build --profile release}. Record \texttt{ocamlopt -config}; the build uses no flambda-specific flags.
  \item \textbf{Inputs.} Preprocess each LOBSTER day with \texttt{src/preprocessor}; record the SHA-256 of both the raw message file and the binary in a replay manifest (\texttt{Replay\_manifest}). Use $\geq$3 days and $\geq$2 tickers; state the depth of each file.
  \item \textbf{Runs.} Pin to one core (\texttt{taskset}); one warm-up run then $\geq$5 timed runs per build and input; record wall, user and system time and the program's own message count. Report median and inter-quartile range.
  \item \textbf{Environment.} Log \texttt{lscpu}, kernel version, memory, and whether the file system is local.
  \item \textbf{Fidelity.} For days with an order-book file, run with \texttt{-verify} and report disagreements per verified snapshot. Count messages outside \bcode{ValidMessage}.
  \item \textbf{Baselines.} Use hand-written engines that are checked to produce the same books, positions and deltas as the verified engine; keep the legacy simulator for continuity only; time external engines on the same inputs after confirming their final books agree with the verified engine, and state what each engine computes. Copy inputs to node-local disk and keep input loading outside every engine's timer.
\end{enumerate}

\paragraph{Shallow-day comparison.} The engines of Table~5 on the depth-limited AAPL day (\texttt{data/demo\_output.bin}, 492{,}059 messages, of which 2{,}975 fail \bcode{ValidMessage}); the engines handle the invalid messages differently, so parity was not checked.
\begin{table}[htbp]
\centering
\caption{The verified and hand-written engines on the shallow 20-level AAPL day (median user CPU of the engine loop over \contempReps{} rotated runs on \texttt{\contempHost}).}
\label{tab:ablation_demo}
\resizebox{\textwidth}{!}{\ablationcoredemotable}
\end{table}

\section{Provenance Module}
\label{app:provenance}

\texttt{Provenance.v} models a lineage chain recording, for each transformation applied to the data, the root source file and byte offset, the raw event code, the adapter version, the transformation and a reason. Transformations are classified as \bcode{Observed}, \bcode{Inferred}, \bcode{Synthesized} or \bcode{Corrected}. A chain starts from a root record and grows by \bcode{append\_record}; \bcode{ValidLineageChain} states that the chain is well formed. The module contains no cryptographic content; dataset hashes are recorded separately by the replay manifest in the shell (Section~6.6). Its five theorems, all closed under the global context:
\begin{itemize}
  \item \bcode{create\_initial\_chain\_valid}: a chain created from a raw record is valid.
  \item \bcode{append\_record\_preserves\_validity}: appending a transformation preserves validity.
  \item \bcode{lineage\_root\_immutable}: appending never changes the root (source file and offset).
  \item \bcode{prefix\_history\_preserved}: the existing history is preserved as an exact prefix, so the chain is append-only.
  \item \bcode{transformation\_chain\_length}: each transformation adds exactly one record.
\end{itemize}
The module is extracted to OCaml (\texttt{provenance\_extracted.ml}, Appendix~\ref{app:trace}), and every event in the shell's canonical event schema carries a record of its type.

\section{Effect of the Extraction Directives}
\label{app:history}

Table~\ref{tab:ablation_full} extends Table~5 with builds that apply successively more of the directives of Table~3. Row~1 extracts integers to machine integers but keeps the specification library's \texttt{FMapAVL} maps, boxed comparisons and list functions; row~2 adds inlined record projections; row~3a adds native maps (\texttt{Map.Make(Int)}), integer comparison and OCaml's list functions while keeping the verified list queue; row~3b substitutes an unverified hand-written queue; row~6 is a legacy hand-written simulator, kept for continuity. Each was built from the commit shown and timed in an earlier job on the same node and core under the protocol of Appendix~\ref{app:bench}. Ratios are formed within each job; the medians of the rows timed in both jobs differ by at most \crossJobShiftPct\%. The builds of rows 1--3b and 6 were checked against row~4c on final book state---resting orders, levels and queue positions---by comparing dumps of their final books (log: \texttt{data/\allowbreak logs/\allowbreak historical\_parity.log}).

Notice that row~3a (commit \texttt{1f00a5b}, 17.655\,s) and row~4c (commit \texttt{08b73e6}, 6.026\,s) are both verified list engines. The 2.93$\times$ speedup between them is separated by 175 commits across which the harness, map directives, and engine internals were refined, so attributing the gap to extraction directives alone is conflated with commit drift; isolating each effect cleanly requires rebuilding all variants within a single commit under feature flags (Appendix~\ref{app:bench}).

\begin{table}[htbp]
\centering
\caption{Effect of the extraction directives on the full-depth AAPL day (5{,}582{,}652 messages; median and inter-quartile range of the engine loop's user CPU time over \ablationReps{} runs per variant on \texttt{\ablationHost}). Rows 4a--5c (commit \texttt{\contempCommit}) are those of Table~5; the other rows come from the earlier job, and ``vs 5b'' is the ratio to row 5b in the same job. Parity against row 4c: ``pass'', same final book, queue positions and delta stream; ``book'', same final book and queue positions, deltas not compared; ``fail'', different book or queue positions. $^{\dagger}$Known not to maintain stored queue positions, as the parity check confirms. $^{\ddagger}$These builds return a zero placeholder for the delta, so delta parity does not apply.}
\label{tab:ablation_full}
\resizebox{\textwidth}{!}{\ablationdensetable}
\end{table}

\paragraph{Where the time goes.} The early builds (rows 1--2) take about \medRowOne\,s and allocate \wordsRowTwo{} words per message. Native maps, comparisons and list functions (row~3a) bring this to \medRowThreeA\,s (\stepMaps$\times$, 381.2\,s vs 17.655\,s) and \wordsRowThreeA{} words per message; the tree queue then gives a further \stepTree$\times$ (row~4a, 4.720\,s), achieving an overall \stepTotal$\times$ speedup ($\sim$81$\times$). Record inlining (row~2) makes no difference. The first step is not about integer or comparison representation: row~1 already extracts integers to machine integers, \texttt{FMapAVL}'s heights are integers, and OCaml represents constant constructors such as \bcode{Lt}/\bcode{Eq}/\bcode{Gt} as immediate values. It is list reversal. The engine reverses a level's queue on every reduction, and in rows 1--2 that reversal is the specification library's \texttt{rev}, defined by repeated append and so quadratic in the queue's length; on the full-depth day, with queues of hundreds of orders, this dominates, while on the shallow day, where queues are short, row~3a is no faster than rows 1--2.\footnote{Commit \texttt{1f00a5b} maps \texttt{rev} to OCaml's linear \texttt{List.rev} in the same commit as the map and comparison directives, so this attribution rests on the code and the allocation figures rather than on an isolated build.} Row~3b replaces the verified queue with a hand-written one that does not maintain stored positions: it is faster than row~3a, but it is not a correct engine.

\paragraph{Shallow day.} The same builds on the depth-limited AAPL day:
\begin{table}[htbp]
\centering
\caption{Effect of the extraction directives on the shallow 20-level AAPL day (median user CPU of the engine loop; rows as in Table~\ref{tab:ablation_full}). $^{\dagger}$Known not to maintain stored queue positions.}
\label{tab:ablation_full_demo}
\resizebox{\textwidth}{!}{\ablationdemotable}
\end{table}
The legacy hand-written simulator (row~6) takes \legacyDemoEndToEnd\,s end to end on that day.


\maketitle

\appendix

\section{Taxonomy of High-Performance Execution Paradigms \& Handoff Substrates}
\label{app:topologies}
\label{sec:paradigms_taxonomy}

Execution architectures in quantitative trading venues and simulation engines trade off execution latency, structural complexity, and formal verifiability. Across commercial production setups, trading systems decouple statistical modelling and decision-making from execution order routing in various forms---ranging from offline weekend parameter fitting to asynchronous inter-thread messaging and hardware register updates.

To evaluate these design choices rigorously, we construct a two-tier architectural taxonomy:
\begin{enumerate}
    \item \textbf{Core System Topologies (Execution Partitioning):} The physical and logical partitioning of compute between market tick processing and quantitative signal evaluation.
    \item \textbf{Inter-Thread Communication (ITC) Handoff Substrates:} The synchronisation mechanisms used to transfer strategy parameters and alpha signals from the slow path to the fast path.
\end{enumerate}

\subsection{Core System Architectural Paradigms (Execution Topologies)}

\subsubsection{Paradigm 1: Decoupled Dual-Loop Topology (VMS Paradigm)}

The Decoupled Dual-Loop architecture provides a framework for online parameter adaptation around a formally verified kernel by partitioning execution into two asynchronous runtime loops:
\begin{enumerate}
    \item \textbf{Cold Path (Intraday Asynchronous Batch Updates):} Performs computationally intensive analytical calculations, risk threshold updates, micro-price drift estimation~\cite{stoikov2018}, latent alpha filtering~\cite{casgrain2019}, and Hawkes process intensity calculations~\cite{bacry2015} off the latency-critical path. The Cold Path operates via \textbf{batch updates} (e.g.\ 1-minute updates over bar data or streaming tick updates) implemented in external runtimes like Python (via stdio JSON IPC), C++, or native OCaml~5 worker domains. (The models implemented in the public artifact are listed in Appendix~\ref{app:strategies}.)
    \item \textbf{Hot Path (Atomic Inline Execution):} Operates at tick rate directly inline with the feed handler, parsing L3 order book ticks, maintaining size-augmented queue priority, evaluating passive fills against an atomic parameter snapshot, and maintaining the invariants proved for the kernel (\bcode{ValidBook}).
\end{enumerate}

\paragraph{Synchronous vs.\ Asynchronous Trade-Offs and Determinism:}
An alternative to the decoupled dual-loop architecture is synchronous inline execution, where statistical re-estimation executes on the tick thread. Synchronous execution eliminates inter-domain communication and atomic synchronization overheads, but any latency spike in statistical re-estimation blocks market data ingestion, inducing head-of-line queuing delays. The decoupled dual-loop architecture resolves this by isolating analytical calculation to an asynchronous domain. In multicore environments, thread scheduling across domains introduces non-deterministic sampling intervals: the fast loop samples the latest parameter snapshot available at tick arrival time, but the exact tick at which a parameter update takes effect can vary across repeated executions depending on operating system thread scheduling.

\paragraph{Infrastructure Scale-Out (Geographically Distributed Multi-Node Grids):}
The Decoupled Dual-Loop topology naturally scales from a single multicore host to multi-exchange statistical arbitrage deployments across geographically separated co-location venues (e.g.\ CME Chicago, NASDAQ Carteret, Eurex Frankfurt)~\cite{laughlin2014,budish2015}. Rather than constituting a separate engine architecture, a distributed grid deploys an autonomous Decoupled Dual-Loop node co-located at each venue. Local Hot Path engines process ticks and manage queue positioning locally, while a centralised portfolio engine periodically transmits macro risk bounds and target portfolio deltas over long-haul links. (VMS itself runs on a single host.)

\paragraph{Single-Threaded Decoupling:}
Decoupling can also be implemented within a single-threaded event loop via sequential handoffs (e.g.\ memoised thunks evaluated at bar boundaries). While single-threaded decoupling eliminates concurrency overhead, any execution latency spike during slow signal calculation directly blocks the tick processing path.

\begin{figure}[htbp]
\centering
\begin{tikzpicture}[scale=0.80, transform shape,
  widebox/.style={draw=blue!60!black, rectangle, fill=blue!10, rounded corners=3pt, font=\sffamily\small, minimum width=9.2cm, minimum height=0.85cm, align=center},
  halfbox/.style={draw=blue!60!black, rectangle, fill=blue!10, rounded corners=3pt, font=\sffamily\small, minimum width=4.3cm, minimum height=0.85cm, align=center},
  quarterbox/.style={draw=blue!60!black, rectangle, fill=blue!10, rounded corners=3pt, font=\sffamily\tiny, minimum width=2.15cm, minimum height=0.85cm, align=center},
  dashedquarterbox/.style={draw=gray!60, rectangle, densely dashed, fill=gray!10, rounded corners=3pt, font=\sffamily\tiny, minimum width=2.15cm, minimum height=0.85cm, align=center},
  groupbox/.style={draw=orange!85!black, fill=orange!5, rounded corners=6pt, thick},
  grouptitle/.style={font=\sffamily\small\bfseries, color=orange!95!black, anchor=north west},
  arrow/.style={->, >=stealth, thick, color=blue!45!gray, opacity=0.75}
]
  \node (uci) [widebox] {\textbf{Unified Connection Interface}\\ (Binary / FIX / SBE Ingestion)};
  \node (sc) [widebox, below=1.3cm of uci] {\textbf{Strategy Controller}\\ (OCaml / C++ Macro Engine)};
  \node (dtp) [widebox, below=0.8cm of sc] {\textbf{Desired Target Positions \& Risk Bounds}};
  \node (execpub) [quarterbox, below left=1.4cm and 0.05cm of dtp.south] {\textbf{exec\_pub\_utils}\\ (Almgren-Chriss)};
  \node (mmpub) [quarterbox, left=0.1cm of execpub] {\textbf{mm\_pub\_utils}\\ (Avellaneda-Stoikov)};
  \node (mmprod) [dashedquarterbox, right=0.1cm of execpub] {\textbf{mm\_prod\_utils}\\ (Prop. MM)};
  \node (execprod) [dashedquarterbox, right=0.1cm of mmprod] {\textbf{exec\_prod\_utils}\\ (Prop. Exec)};
  \node (reconciler) [widebox, below=0.8cm of execpub.south east] {\textbf{Batch Reconciler \& Passive Queue Tracker}};
  \node (ucw) [widebox, below=1.4cm of reconciler] {\textbf{Unified Connection Wrapper}};
  \node (lob) [halfbox, below left=0.8cm and 0.15cm of ucw.south] {\textbf{Verified LOB Core}\\ (Backtest Simulator)};
  \node (live) [halfbox, below right=0.8cm and 0.15cm of ucw.south] {\textbf{Live Exchange Gateway}\\ (Production Venue)};
  \begin{scope}[on background layer]
    \path ([xshift=-0.4cm, yshift=0.85cm]uci.north west) coordinate (c1nw) ([xshift=0.4cm, yshift=-0.35cm]uci.south east) coordinate (c1se);
    \draw[groupbox] (c1nw) rectangle (c1se);
    \node[grouptitle] at ([xshift=0.3cm, yshift=-0.15cm]c1nw) {1. Data Ingestion Container};
    \path ([xshift=-0.4cm, yshift=0.85cm]sc.north west) coordinate (c2nw) ([xshift=0.4cm, yshift=-0.35cm]dtp.south east) coordinate (c2se);
    \draw[groupbox] (c2nw) rectangle (c2se);
    \node[grouptitle] at ([xshift=0.3cm, yshift=-0.15cm]c2nw) {2. Pricing \& Bounds Container (Slow Loop)};
    \path ([xshift=-0.4cm, yshift=0.85cm]mmpub.north west) coordinate (c3nw) ([xshift=0.4cm, yshift=-0.35cm]reconciler.south east) coordinate (c3se);
    \draw[groupbox] (c3nw) rectangle (c3se);
    \node[grouptitle] at ([xshift=0.3cm, yshift=-0.15cm]c3nw) {3. Execution Logic Container};
    \path ([xshift=-0.4cm, yshift=0.85cm]ucw.north west) coordinate (c4nw) ([xshift=0.4cm, yshift=-0.35cm]live.south east) coordinate (c4se);
    \draw[groupbox] (c4nw) rectangle (c4se);
    \node[grouptitle] at ([xshift=0.3cm, yshift=-0.15cm]c4nw) {4. Order Routing Container (Fast Loop)};
  \end{scope}
  \draw [arrow] (uci) -- (sc);
  \draw [arrow] (sc) -- (dtp);
  \draw [arrow] (dtp.south -| mmpub.north) -- (mmpub.north);
  \draw [arrow] (dtp.south -| execpub.north) -- (execpub.north);
  \draw [arrow] (dtp.south -| mmprod.north) -- (mmprod.north);
  \draw [arrow] (dtp.south -| execprod.north) -- (execprod.north);
  \draw [arrow] (mmpub.south) -- (reconciler.north -| mmpub.south);
  \draw [arrow] (execpub.south) -- (reconciler.north -| execpub.south);
  \draw [arrow] (mmprod.south) -- (reconciler.north -| mmprod.south);
  \draw [arrow] (execprod.south) -- (reconciler.north -| execprod.south);
  \draw [arrow] (reconciler) -- (ucw);
  \draw [arrow] (ucw.south) -- +(0,-0.4) -| (lob.north);
  \draw [arrow] (ucw.south) -- +(0,-0.4) -| (live.north);
\end{tikzpicture}
\caption{The Decoupled Verified Architecture, displaying the four execution containers and the dual-loop decoupling between slow macro pricing and fast verified order routing. Dashed components are proprietary and not part of the public artifact; the public VMS artifact provides the verified LOB core as a backtest simulator, binary ingestion, and the public strategy modules. FIX/SBE ingestion and the live exchange gateway belong to the reference architecture, not to VMS.}
\label{fig:decoupled_architecture}
\end{figure}

\subsubsection{Paradigm 2: Monolithic Inline Single-Threaded Topology}

The Monolithic Inline architecture is the standard paradigm for ultra-low-latency C++ and Rust market-making engines~\cite{bilokon2023,spuler2025}. The entire execution pipeline---network packet ingestion (kernel-bypass socket processing, for example via Solarflare OpenOnload~\cite{solarflare2023}), market data parsing, signal evaluation, pre-trade risk checks, and FIX/SBE order routing---executes inline on a single CPU core pinned with core affinity (\texttt{taskset}). To avoid cache invalidation cascades and memory bus contention on the pinned hot core~\cite{drepper2007}, production systems traditionally rely on \textbf{static offline calibration}, loading fixed strategy parameters into static memory at startup. When intraday updates are attempted via worker threads writing to shared memory, atomic writes risk cache-line contention on the hot core's L1/L2 lines, degrading execution determinism.

\subsubsection{Paradigm 3: Hardware-Offload Hybrid Topology}

The FPGA Hardware Offload architecture represents the nanosecond performance frontier~\cite{leber2011,lockwood2012}. Feed parsing (NASDAQ ITCH / CME MDP 3.0~\cite{cme2024}), order book reconstruction, static pre-trade risk gates, and tick-to-trade response generation are implemented directly in hardware logic blocks on an FPGA card (a SmartNIC programmed in VHDL or SystemVerilog). This architecture enforces a physical split between the Hardware Hot Path (FPGA firmware) and the Software Cold Path (host CPU)~\cite{exegy2022}. Host software operates asynchronously, writing pricing bounds and risk thresholds into FPGA registers (\emph{``software decides what to want, hardware decides when to fire''}). An Exegy patent describes this division in so many words: a hardware ``fast path trade logic'' stage adds, modifies and cancels orders under conditions specified by the trading application, while ``the remainder of trading decisions are performed by trading application logic implemented in software'' on the host's general-purpose cores~\cite{exegy2022}. Designs of this kind are benchmarked by tick-to-trade time; in the STAC-T0 benchmark, which measures the network input/output path without trading logic, an Exegy/AMD FPGA system recorded a minimum of 13.9\,ns~\cite{stac2024}.

\subsection{Taxonomy of Slow-to-Fast Loop Handoff Substrates}

Within decoupled execution topologies, trading engines employ different inter-thread and inter-process communication (ITC) substrates to pass strategy parameters ($\mathcal{P}$) and alpha signals from the Cold Path to the Hot Path. We classify these handoff substrates across seven primary mechanisms.\footnote{Latency profiles in this taxonomy reflect standard x86-64 hardware memory hierarchy tiers (in-core cache hits, inter-core cache-line invalidation transfers, memory-mapped IPC, and kernel context switches; cf.~\cite{drepper2007}), rather than direct simulator benchmark measurements.}

\begin{enumerate}
    \item \textbf{Single-Threaded Sequential Handoff (In-Core Register / L1 Hit):} Evaluates memoised thunks sequentially on the same thread at bar boundaries. Eliminates concurrency overhead entirely, but slow signal calculation directly blocks tick processing if execution time spikes.
    \item \textbf{Atomic Single-Writer Cell (VMS Pattern, Inter-Core Cache Transfer):} Dereferences an atomic pointer (\bcode{Atomic.t}) to an immutable snapshot of strategy parameters lock-free via acquire-release semantics under the Single-Writer Principle. In VMS (\bcode{Slow\_signal}), reading the cell compiles to a single aligned load, with no fence needed under x86-64 Total Store Order, eliminating mutex lock contention and ring-buffer barrier overhead.
    \item \textbf{Seqlock on Padded Struct (Inter-Core Cache Transfer, Optimistic Read):} The writer increments a sequence version counter before and after updating a padded parameter struct. The reader optimistically reads the payload and checks that the version counter remains unchanged. Provides zero-contention reads for multi-word structs when the parameter payload exceeds a single 64-bit atomic word.
    \item \textbf{Double-Buffered Pointer Swap (Inter-Core Pointer Exchange):} The Cold Path writes updated strategy parameters into an inactive buffer and performs an atomic pointer exchange (\bcode{Atomic.exchange}). Prevents structure tearing for large parameter vectors without requiring version-check retries.
    \item \textbf{Lock-Free SPSC Queue / LMAX Disruptor (Shared Cache-Line Sequence Barrier):} Routes parameter updates through lock-free single-producer single-consumer (SPSC) ring buffers with atomic head and tail sequence barriers~\cite{disruptor2011,fowler2011}. Ideal for streaming sequential updates, but parameter updates queue behind in-flight events, and sequence barriers add cache-line traffic.
    \item \textbf{Shared Memory SPSC Corridor (OS Page Table / DRAM Transfer):} Uses memory-mapped files (\bcode{mmap}) with atomic sequence indices to pass updates across separate OS processes on the same physical host (e.g.\ model server to execution daemon).
    \item \textbf{OS-Mediated IPC / Socket / Pipe / stdio (Kernel Context Switch \& Buffer Copy):} Passes JSON or SBE messages over OS sockets or stdio pipes. Used by VMS's strategy bridge to interface interpreted Python quantitative models with the verified OCaml engine.
\end{enumerate}

\begin{table}[htbp]
\centering
\scriptsize
\setlength{\tabcolsep}{3pt}
\renewcommand{\arraystretch}{1.15}
\caption{Taxonomy of handoff substrates and execution topologies. Latency tiers reflect architectural memory hierarchy levels (see the footnote above).}
\label{tab:matrix}
\begin{tabularx}{\textwidth}{>{\hsize=0.85\hsize\raggedright\arraybackslash}X >{\hsize=0.6\hsize\raggedright\arraybackslash}X >{\hsize=0.75\hsize\raggedright\arraybackslash}X >{\hsize=0.6\hsize\raggedright\arraybackslash}X >{\hsize=1.1\hsize\raggedright\arraybackslash}X >{\hsize=2.1\hsize\raggedright\arraybackslash}X}
\toprule
\textbf{Handoff Substrate} & \textbf{Hardware Tier} & \textbf{Mechanism} & \textbf{Complexity} & \textbf{Verification status in VMS} & \textbf{Systems Context \& Target Applications} \\
\midrule
\textbf{Single-Threaded Event Loop} & In-core L1 hit & Memoised thunk & None & -- & Scripted event loops; blocks tick execution if slow \\
\textbf{Atomic Single-Writer Cell} & Inter-core cache transfer & \bcode{Atomic.t} acquire/release & Minimal & Used; shell unverified, kernel verified & \textbf{VMS (\bcode{Slow\_signal}), HFT parameter mailboxes} \\
\textbf{Seqlock on Padded Struct} & Inter-core cache transfer & Version counter check & Low & -- & C++ HFT bar-to-tick handoffs for multi-word structs \\
\textbf{Double-Buffered Swap} & Pointer flip + fence & Atomic pointer flip & Low & -- & Large strategy parameter vectors (prevents tearing) \\
\textbf{Lock-Free SPSC / Disruptor} & Sequence barrier line & Ring-buffer sequence & Medium & -- & LMAX Disruptor, streaming event update queues \\
\textbf{Shared Memory SPSC} & Page table / DRAM & \bcode{mmap} + atomic index & High & -- & Out-of-process model server on the same physical host \\
\textbf{OS Socket / Pipe / stdio} & Kernel context switch & OS-mediated IPC & High & Used; unverified & \textbf{VMS strategy bridge (JSON over stdio)} \\
\bottomrule
\end{tabularx}
\end{table}

\subsection{Lock-Free Synchronisation, Read-Copy Update (RCU), and Atomic Parameter Mailboxes}

In high-frequency trading architectures, execution latency and state consistency are in constant tension. Locks (e.g.\ \texttt{pthread\_mutex}) introduce context switches and unbounded priority inversion, making them unsuitable for microsecond-critical loops. Conversely, unlocked shared memory access risks catastrophic data races.

To reconcile these requirements, modern execution engines rely on lock-free concurrency primitives. Three single-writer lock-free patterns are in common use for state synchronisation and parameter exchange; VMS implements the third:

\begin{enumerate}
    \item \textbf{Single-Writer Ring Buffers (LMAX Disruptor):} Used for sequential order flow event ingestion. A single producer updates a sequence counter using release-acquire semantics, eliminating lock contention while ensuring strict FIFO processing, at the price of sequence-barrier polling and tail tracking~\cite{disruptor2011}.
    \item \textbf{Read-Copy Update (RCU):} Used for low-frequency structural updates. Readers access data lock-free via atomic pointer dereferencing. When updating, the writer allocates a fresh copy, performs modifications, and atomically swaps the pointer (\texttt{atomic\_store\_explicit}). Reclamation of old memory is deferred until all active reader epochs complete (\bcode{synchronize\_rcu})~\cite{mckenney1998,desnoyers2012}.
    \item \textbf{Single-Writer Atomic Parameter Mailboxes (VMS Approach):} Used in VMS for decoupling slow-path strategy estimation (for example Avellaneda--Stoikov parameters) from the fast-path verified engine. The strategy thread publishes parameter updates $\mathcal{P} = \langle r, \delta^a, \delta^b, q_{max} \rangle$---the reservation price, the ask and bid quote offsets, and the inventory limit---to a lock-free atomic mailbox (\bcode{Atomic.t}). On 64-bit x86 (Total Store Order) hardware, \bcode{Atomic.get} compiles to a single aligned 64-bit load with no memory fence (\texttt{mfence}); aligned 64-bit loads are atomic on this architecture, so the engine samples the latest parameter snapshot inline without blocking tick execution.\footnote{OCaml~5's minor collections are stop-the-world across domains~\cite{sivaramakrishnan2020}, so allocation in the slow loop can pause the fast loop: the mailbox is lock-free, not pause-free.}
\end{enumerate}

\begin{figure}[htbp]
  \centering
  \begin{tikzpicture}[scale=0.82, transform shape,
      node distance=1.8cm and 2.2cm,
      box/.style={draw, rectangle, rounded corners=3pt, minimum width=2.4cm, minimum height=1.0cm, align=center, font=\small},
      arrow/.style={->, >=stealth, thick}
    ]
    \node [box, fill=blue!10] (strat) {\textbf{Quantitative Strategy}\\\textit{(Cold Path / Python/C++)}};
    \node [box, fill=yellow!20, right=of strat] (mailbox) {\textbf{Atomic Mailbox}\\\bcode{Atomic.t / RCU}\\\textit{Lock-Free Swap}};
    \node [box, fill=green!10, right=of mailbox] (engine) {\textbf{Verified Matching Kernel}\\\textit{(Hot Path / OCaml 5)}};
    \draw [arrow, color=blue!70!black] (strat) -- (mailbox) node[midway, above, font=\scriptsize] {Publish $\mathcal{P}_{k}$};
    \draw [arrow, color=green!50!black] (mailbox) -- (engine) node[midway, above, font=\scriptsize] {Sample $\mathcal{P}$};
    \begin{scope}[on background layer]
      \node [draw=black!40, dashed, fill=black!2, fit=(strat) (mailbox) (engine), inner sep=10pt, label=below:{\scriptsize Dual-Loop Decoupled Execution Architecture}] {};
    \end{scope}
  \end{tikzpicture}
  \caption{Decoupled Dual-Loop Execution Architecture. The quantitative strategy loop estimates parameters $\mathcal{P}$ off the latency-critical path and publishes them to a lock-free atomic parameter mailbox. The verified kernel samples the snapshot inline without lock contention.}
  \label{fig:dual_loop_architecture}
\end{figure}

The two broad routes from a verified specification to executable code---forward synthesis and reverse translation---are compared in Section~2 (Figure~1).
\section{Parameter Exchange Mechanics: Mailbox vs.\ Alternative Communicators}
\label{sec:parameter_exchange_mechanics}
\label{app:exchange}

The parameter gateway connecting the background Cold Path and the latency-critical Hot Path can be implemented via several distinct concurrency and communication paradigms. The choice of communicator directly dictates the execution determinism and tail-latency profile of the engine:

\begin{enumerate}
    \item \textbf{Mutexes and Spinlocks (Mutual Exclusion Primitives):} The cold path acquires a mutex (\texttt{std::mutex}, \texttt{pthread\_rwlock}) or spinlock (\texttt{pthread\_spinlock\_t}) while writing parameter updates to shared memory.
    \begin{itemize}
        \item \textbf{Advantages:} Straightforward software implementation; supports arbitrary multi-word data structures without pointer indirection.
        \item \textbf{Disadvantages:} Mutex acquisition introduces lock contention jitter and OS kernel context switches (\texttt{sys\_futex}) on the Hot Path. Spinlocks avoid kernel transitions but risk stalling a CPU core if the cold thread is preempted by the OS scheduler while holding the lock.
    \end{itemize}
    \item \textbf{IPC Sockets and Named Pipes (Cross-Process Boundaries):} The cold strategy engine operates as a separate process (e.g.\ Python, R, or Julia) and transmits parameter updates over non-blocking Unix domain sockets (\texttt{AF\_UNIX}) or local pipes.
    \begin{itemize}
        \item \textbf{Advantages:} Complete process isolation and multi-language runtime flexibility.
        \item \textbf{Disadvantages:} OS socket buffer copying and \texttt{epoll} event loop wakeups add microsecond-scale latency per message, making inter-process sockets unsuitable for the tick path itself.
    \end{itemize}
    \item \textbf{Sequence Locks (Seqlocks):} The cold path brackets parameter updates with atomic version counter increments (odd during writes, even during quiet states). The hot path reads the counter before and after reading parameter values~\cite{rigtorp,mckenney2021}.
    \begin{itemize}
        \item \textbf{Advantages:} Lock-free reads; allows inline updating of multi-word parameter structures without dynamic heap allocation.
        \item \textbf{Disadvantages:} The Hot Path must retry parameter reads whenever a cold write occurs concurrently, creating read-retry penalties during rapid volatility spikes.
    \end{itemize}
    \item \textbf{Ring Buffers (Disruptor Sequence Barriers):} Parameter updates are enqueued as discrete sequence events into a lock-free circular ring buffer shared between cold and hot threads~\cite{disruptor2011,fowler2011}.
    \begin{itemize}
        \item \textbf{Advantages:} High multi-producer event throughput; clean event-sourcing audit trail.
        \item \textbf{Disadvantages:} Parameter updates queue behind in-flight market events, and readers pay sequence-counter polling overhead.
    \end{itemize}
    \item \textbf{Single-Writer Atomic Parameter Mailbox (VMS Paradigm):} The Cold Path allocates a fresh immutable parameter vector snapshot $\mathcal{P}_k$ and publishes its pointer to a single-slot atomic cell (\bcode{Atomic.t}) via release semantics. The Hot Path samples the latest pointer inline via acquire semantics (\bcode{Atomic.get}).
    \begin{itemize}
        \item \textbf{Advantages:} $O(1)$ lock-free sampling; no lock contention; no read-retry loops; the read itself allocates nothing.
        \item \textbf{Disadvantages:} Requires an immutable snapshot allocation on the cold path for every update, and RCU-style deferred reclamation (performed in OCaml by the garbage collector); delivers only the latest value, not every update.
    \end{itemize}
\end{enumerate}

\subsection{Quantitative Strategy Layer \& Microstructure Execution Algorithms}
\label{app:strategies}

It is essential to distinguish the underlying \emph{systems software architecture} from the \emph{quantitative strategy layer} (the mathematical algorithms calculating quotes, inventory risk, and optimal execution trajectories). Decoupling strategy logic into the unverified imperative shell allows strategy developers to iterate on algorithms without risking corruption of the formally verified limit order book state invariants. In the architecture of Figure~\ref{fig:decoupled_architecture}, Container~3 hosts the classical microstructure models: passive market-making frameworks (Avellaneda--Stoikov inventory risk optimisation~\cite{avellaneda2008} and the Gu\'eant--Lehalle--Fern\'andez-Tapia closed-form solutions~\cite{gueant2013}), self-exciting Hawkes process intensity estimators for volume arrival and volatility clustering~\cite{bacry2015}, Almgren--Chriss optimal liquidation trajectories~\cite{almgren2000,cartea2015}, and Engle--Granger cointegration signals for statistical arbitrage~\cite{engle1987}. Operating over bar-aggregated macro feature vectors in the slow loop and real-time L3 tick streams in the fast loop, these models generate quote adjustments and execution orders transmitted to the fast loop via lock-free atomic mailboxes.

The public VMS artifact implements a subset. \texttt{Slow\_signal} provides passive styles Avellaneda--Stoikov~\cite{avellaneda2008} and Cartea--Jaimungal~\cite{cartea2015} (and a placeholder for proprietary models), and directional styles Almgren--Chriss~\cite{almgren2000}, TWAP and VWAP; the Gu\'eant--Lehalle--Fern\'andez-Tapia, Hawkes, micro-price~\cite{stoikov2018}, latent-alpha~\cite{casgrain2019} and Engle--Granger models are not implemented. Avellaneda--Stoikov quote around the reservation price
\[ r(s,q,t) = s - q\,\gamma\,\sigma^{2}(T-t), \qquad \delta^{a}+\delta^{b} = \gamma\,\sigma^{2}(T-t) + \tfrac{2}{\gamma}\ln\!\Big(1+\tfrac{\gamma}{\kappa}\Big), \]
where $s$ is the mid-price, $q$ the inventory, $\gamma$ the risk aversion, $\sigma$ the volatility, $T-t$ the time remaining, $\kappa$ the decay rate of order-arrival intensity with distance from the mid, and $\delta^{a},\delta^{b}$ the ask and bid distances from $r$. The Almgren--Chriss optimal holdings follow
\[ x_j = X_0\,\frac{\sinh(\kappa(T-t_j))}{\sinh(\kappa T)}, \]
where $X_0$ is the initial position, $t_j$ the $j$-th trading time and $\kappa$ the urgency parameter set by risk aversion, volatility and temporary impact.

\section{Extended Literature Review}
\label{app:related}

\subsection{Functional Runtimes and Memory Management: Allocation-Free Hot Paths and Constant-Time Reference Counting}

Section~2 reviews Jane Street's use of OCaml and Lean~4's Perceus scheme. Two further lines of work bear on the hot path. To keep garbage-collection pauses out of latency-sensitive execution corridors, Jane Street's OCaml toolchain provides \texttt{@zero\_alloc} annotations, which check at compile time that annotated functions in the \emph{hot path} perform no heap allocation. In language design, Lam and Parreaux~\cite{lam2024} revisit lazy reference counting to obtain constant-time memory management for functional programs: allocation and deallocation take bounded time, preventing latency spikes during the deallocation of deep structures, without leaking memory when allocation sizes are uniform. Neither mechanism is available to Rocq extraction, whose output is ordinary garbage-collected OCaml (Section~8.3).

\subsection{Relaxed Memory Consistency (RMC) and Concurrent Separation Logic}

Verifying lock-free concurrent algorithms on modern multicore hardware requires reasoning under Relaxed Memory Consistency (RMC). M\'{e}vel and Jourdan~\cite{mevel2021} verified a lock-free Multiple-Producer Multiple-Consumer (MPMC) bounded queue under Release-Acquire memory semantics using the Cosmo framework, an extension of Iris concurrent separation logic inside Rocq. Cosmo introduced explicit thread views ($\uparrow V$) into separation logic assertions, formalising atomic view transfer to guarantee that consumer threads safely acquire memory updates published by producer threads without global locking.

Park et al.~\cite{park2024} developed the Object Modification Order (OMO) proof framework within the iRC11 separation logic in Rocq. OMO generalises the C11 modification order to an object-local setting and provides a \texttt{commit-with} relation that connects the linearisation points of upper-level libraries to those of the libraries they are built on; with it the authors verify the linearisability of the Michael--Scott queue, the elimination stack and Folly's MPMC queue under relaxed memory for the first time. Park et al.~\cite{park2025} extended weak-memory verification to lock-free pointer traversals by introducing the ``shadowed-by'' relation, which formalises outdated edges, and a per-key linearisable history specification, verifying a lock-free list, skiplist and skiplist-based priority queue. For persistent memory architectures, Vindum and Birkedal~\cite{vindum2023} developed Spirea, a mechanised concurrent separation logic for weak persistent memory. Any of these would be a starting point for verifying VMS's atomic-cell handoff, which is currently trusted.

\subsection{Lock-Free Synchronisation, Read-Copy Update (RCU), and Atomic Parameter Mailboxes}
\label{sec:lit_review_concurrency}

The \emph{atomic mailbox}---formally defined in the concurrent systems literature as a lock-free single-slot atomic register or non-blocking shared cell (Herlihy~\cite{herlihy1991}; Herlihy and Shavit~\cite{herlihy2012})---provides a non-blocking communication channel between asynchronous processing domains. Unlike multi-element FIFO queues, an atomic mailbox maintains a single-element reference slot where a single writer publishes updated state snapshots via atomic pointer swaps, and readers concurrently sample the latest snapshot without lock acquisition or queueing delay. Slot-based asynchronous communication mechanisms achieve the same effect without atomic pointer operations: Simpson's four-slot mechanism~\cite{simpson1990} lets a single writer and a single reader exchange the latest coherent value with neither ever waiting, and Chen and Burns reduced the slots to three on multiprocessors~\cite{chen1997} and gave loop-free variants based on timing properties~\cite{chen1999}.

Across modern systems programming languages, the atomic mailbox pattern is implemented via language-native lock-free primitives: in C++ via \texttt{std::atomic<T*>} pointer swaps under Release-Acquire memory ordering~\cite{williams2019} and versioned seqlocks~\cite{rigtorp,mckenney2021}; in Rust via lock-free atomic pointer containers (\texttt{ArcSwap}) and non-blocking triple-buffering cells; and in OCaml~5 via \texttt{Atomic.t} references shared across multicore domains~\cite{sivaramakrishnan2020} under a formally specified memory model that bounds the effect of data races~\cite{dolan2018}.

The memory-consistency foundation for atomic parameter publishing is Read-Copy Update (RCU), pioneered by McKenney and Slingwine~\cite{mckenney1998} and formalised for userspace runtimes by Desnoyers et al.~\cite{desnoyers2012}. RCU establishes a single-writer, multiple-reader publishing protocol: reader threads concurrently access shared memory pointers without lock-acquisition overhead, while a single writer updates shared parameters by allocating a new snapshot block, publishing the updated pointer via atomic store operations with memory barriers (\texttt{std::memory\_order\_release}), and deferring reclamation of old snapshot memory until active reader grace periods elapse. While the 64-bit atomic pointer cell itself undergoes a single MESI cache-line invalidation upon write, the payload data is an immutable snapshot block, preventing subsequent cache invalidation traffic for active readers.

In high-performance trading architectures, the predominant concurrent event-handling paradigm has been the LMAX Disruptor ring buffer (Fowler~\cite{fowler2011}; Thompson et al.~\cite{disruptor2011}). The Disruptor routes all incoming events and strategy updates through a sequential FIFO ring buffer. While highly effective for event processing, sequence barriers primarily read padded sequence counters (a general coordination cost rather than a parameter bottleneck). However, queueing parameter updates in a FIFO sequence forces them to wait behind in-flight market events, introducing unnecessary queueing delay. High-frequency systems practitioners (Gross, Optiver~\cite{gross2022}) distinguish between event-sequencing FIFO queues (used for order flow routing) and lock-free versioned parameter stores (used for publishing the latest market state and pricing parameters).

Under single-writer parameter hand-off (as implemented in VMS's zero-allocation three-slot \texttt{Float.Array.t} / \texttt{Atomic.t} domain mailbox), parameter updates bypass FIFO queueing entirely. The execution \emph{hot path} consumes the latest parameter snapshot without queueing behind market events, while \texttt{--replay-sync} waits on the published corridor sequence number for deterministic backtests (avoiding equal-timestamp coalescing); isolating the slow path in a separate OS process over POSIX shared memory remains a possible extension where OS-level GC isolation is required.

\subsection{Execution Hardware Taxonomies and Actionable Latency}
\label{sec:lit_review_hardware}

The architectural separation between latency-critical execution corridors (\emph{hot path}) and background analytical estimation loops (\emph{cold path}) is a well-established pattern in computer systems and high-frequency trading architecture~\cite{ousterhout1990,mogul1997,cook2017}. TCP header prediction, which handles an in-order segment with a handful of checks and leaves all other segments to the full protocol code, is a classic systems example~\cite{jacobson1990}. In the trading setting, Cook~\cite{cook2017} describes the distinction between the execution \emph{hot path}---the tightly bounded sequence of operations directly processing incoming market data ticks---and the off-path \emph{cold path} handling heavy quantitative estimation, risk auditing, and strategy recalibration. Some designs move work explicitly between the two: Bilokon, Lucuta and Shermer change branch conditions on the cold path so that the hot path can take them without a conditional check~\cite{bilokon2023semistatic}. Hardware acceleration platforms (Exegy, U.S.\ Patent 11,263,695 B2~\cite{exegy2022}; Alacritech's fast-path network interface~\cite{alacritech2008}) codify a hardware fast path for latency-critical processing parameterised by software hosted off the critical path. Microarchitectural guidelines (Fog~\cite{fog2023}; Drepper~\cite{drepper2007}; Spuler~\cite{spuler2025}; Bilokon and Gunduz~\cite{bilokon2023}) recommend that execution loops avoid heap allocation, align data to 64-byte cache lines, and move non-critical estimation and exception logic off the execution path (\emph{slowpath removal}~\cite{cook2017}). Industry benchmark bodies formalise this execution corridor via the STAC-T0 and STAC-T1 tick-to-trade latency benchmarks~\cite{stac2024}.

\subsection{Stochastic Optimal Control Separation Principles}
\label{sec:lit_review_control}

The time-scale separation between background analytical estimation and fast execution serves as an intuitive system analogy to the \emph{Separation Principle of Stochastic Optimal Control}~\cite{wonham1968,georgiou2013}. Under stochastic control theory, optimal control of a partially observed plant decouples into an optimal state estimator and a deterministic control law. In quantitative trading systems, this analogy reflects the structural division between the investment decision layer (what and how much to trade) and the execution algorithm layer (how to work the order)~\cite{perold1988,almgren2000,kissell2013}, allowing background estimation models (such as micro-price fair value~\cite{stoikov2018}, latent alpha filtering~\cite{casgrain2019}, and Hawkes intensity estimation~\cite{bacry2015}) to parameterise execution logic without sitting on the tick-to-fill path. We offer this only as an analogy; nothing in VMS depends on it.

\section{Market Data Ingestion Tiers}
\label{app:tiers}

To unify execution across heterogeneous market data streams, market data ingestion is structured into four tiers:
\begin{enumerate}
    \item \textbf{L0 Wire Stream (Raw Packets):} Decodes raw network datagrams (e.g.\ MoldUDP64, CME MDP~3.0 SBE~\cite{cme2024}) directly off network interfaces. Packet loss or sequence gaps require recovery from a snapshot or retransmission channel.
    \item \textbf{L1 Top-of-Book (BBO):} Ingests best bid and offer prices and quantities ($P_{\text{bid}}, P_{\text{ask}}$) for real-time quantitative signal estimation.
    \item \textbf{L2 Aggregated Depth:} Ingests total level volume $V(P)$ without order identifiers.
    \item \textbf{L3 Full Order Stream:} Ingests explicit order events (\bcode{Submit}, \bcode{Cancel}, \bcode{Delete}, \bcode{ExecuteVisible}) into the formally verified Rocq engine (\bcode{TreeBook.v} / \bcode{ListBook.v}).
\end{enumerate}
VMS replays L3 streams from files; live L0 decoding, and L1/L2 feeds with snapshot resynchronisation (Section~6), are outside the verified kernel and not implemented.

\bigskip
\noindent{\large\bfseries Part II --- The Formal Development: A Guide to the Open-Source Proofs}
\renewcommand{\_}{\textunderscore\allowbreak}